\documentclass[11pt]{article}
\pdfoutput=1

\usepackage[margin=1in]{geometry}
\usepackage[T1]{fontenc}
\usepackage[utf8]{inputenc}
\usepackage{microtype}
\usepackage{amsmath,amssymb,amsthm}
\usepackage{mathrsfs}
\usepackage{booktabs}
\usepackage{array}
\usepackage{enumitem}
\usepackage{xstring}
\usepackage{tikz}
\usetikzlibrary{automata,positioning,arrows.meta,decorations.pathreplacing,calc}
\usepackage[colorlinks=true,citecolor=blue!60!black,linkcolor=blue!60!black,urlcolor=blue!60!black]{hyperref}

\definecolor{posfill}{HTML}{D6EAF8}
\definecolor{posline}{HTML}{1B6CA8}
\definecolor{negfill}{HTML}{FADBD8}
\definecolor{negline}{HTML}{B03A2E}
\definecolor{obsfill}{HTML}{FCF3CF}
\definecolor{obsline}{HTML}{B9770E}

\newcommand{\ColorSwatch}[2]{%
  \tikz[baseline=-0.45ex]\draw[fill=#1, draw=#2, thick, rounded corners=1.2pt] (0,0) rectangle (1.35em, 1.55ex);%
}

\newtheorem{theorem}{Theorem}[section]
\newtheorem{lemma}[theorem]{Lemma}

\theoremstyle{definition}
\newtheorem{definition}[theorem]{Definition}
\newtheorem{example}[theorem]{Example}
\theoremstyle{remark}
\newtheorem{remark}[theorem]{Remark}

\newcommand{\Sig}{\Sigma}
\newcommand{\Pow}{\mathcal{P}}
\newcommand{\Klat}{\mathcal{K}}
\newcommand{\Matches}{\mathrm{Matches}}
\newcommand{\Lang}{\mathscr{L}}
\newcommand{\Pref}{\mathrm{Pref}}

\newcommand{\firstAt}{\mathrm{firstAt}}
\newcommand{\exactAt}{\mathrm{exactAt}}
\newcommand{\minLen}{\ell_{\min}}
\newcommand{\nxt}{\mathrm{next}}
\newcommand{\Mfwd}{\mathcal{M}_P^{\rightarrow}}
\newcommand{\Mret}{\mathcal{M}_P^{\leftarrow}}
\newcommand{\AgdaSize}{\small}
\DeclareRobustCommand{\AgdaId}[1]{{\AgdaSize\ttfamily\noexpandarg\StrSubstitute{#1}{-}{-\allowbreak}}}
\newcommand{\SafeFlags}{\texttt{-{}-safe -{}-without-K}}

\title{\textbf{Two Directions of FSM Stepping:}\\
Deriving KMP, Boyer--Moore, Character-Class, and $\varepsilon$-Free Regular-Expression Matchers via Path-Sensitive Binding-Time Analysis}

\author{Christopher Dutchyn\\
Department of Computer Science, University of Saskatchewan\\
\texttt{cjd032@usask.ca} \quad $\cdot$ \quad ORCID: \href{https://orcid.org/0000-0002-0023-3088}{0000-0002-0023-3088}}

\date{December 2026}

\begin{document}
\maketitle

\begin{center}
\begin{minipage}{0.82\textwidth}
\centering\itshape
Dedicated to the memory of \textbf{Jean-Paul Tremblay} (1938--2026),\\
prominent Canadian computer scientist, Professor Emeritus at the University of Saskatchewan,
departmental arm-wrestling champion, and co-author of
\textup{The Theory and Practice of Compiler Writing}~\cite{TremblaySorenson1985_CompilerWriting}
and \textup{An Introduction to Data Structures with Applications}~\cite{TremblaySorenson1984_DataStructures}.
\end{minipage}
\end{center}
\vspace{1em}

\begin{abstract}
Multiple derivations of settled theorems matter because a structural proof supplies a transferable lens across neighboring problems. Starting from a naive all-matches runner sliding a length-$N$ single-window finite-state machine across a buffer $B$, we parameterize stepping direction (forward $\rightarrow$ vs.\ retrograde $\leftarrow$) and specialize restarts via path-sensitive information propagation over the powerset lattice $\Klat = (\Pow(\Sig), \subseteq)$.

Over literal strings, forward specialization derives Weak KMP ($\pi$) and Strong KMP ($\nxt$), while retrograde specialization derives Boyer--Moore, Horspool, and Galil prefix-memory skipping along a $2 \times 2$ axis of \emph{direction} (boundary vs.\ interior overlap) and \emph{cross-shift memory} (remember vs.\ forget). Generalizing to non-empty character classes $R = C_0 \cdots C_{N-1}$ yields an exact 4-way Myhill--Nerode characterization: $\Lang(\Sig^* \cdot R)$ admits an oblivious $\le (N+1)$-state DFA (hence $N+1$ states) iff $R$ is \emph{forward-BTA-clean}, iff partial-overlap Case~3 never occurs; non-clean patterns require $\ge N+2$ states (reaching $2^N$ on $\{\texttt{a}\}\Sig^{N-1}$ and strictly growing chains), whereas forgetful retrograde \emph{Class-BM} uses $O(N + |\Sig|)$ shift tables on arbitrary class patterns. For $\varepsilon$-free regular expressions ($\minLen(R) \ge 1$), we connect forward Brzozowski derivatives to BNDM factor skips and Class-BM filtering over both a syntactic envelope ($\firstAt$) and a provably sharp derivative envelope ($\exactAt$). Core theorems and executable runners are mechanized in 6,342 lines of self-contained \SafeFlags{} Agda~2.9.0.
\end{abstract}

\section{Introduction: Vistas, Journeys, and Transferable Lenses}
\label{sec:intro}

In contemporary computer science and mathematics—especially amid rapid advances in automated theorem proving and large language models—it is tempting to treat mathematical work as the pursuit of a gold star: a single formal certificate establishing that a theorem holds. Yet practicing mathematicians have long emphasized that proofs are not merely binary verifiers of truth; they are vehicles of conceptual architecture. Proofs are discovered, formalisms are created, and multiple derivations of the same result are prized precisely because each proof opens a different vista onto the surrounding terrain.

William P. Thurston articulated this distinction sharply in his landmark essay \emph{On Proof and Progress in Mathematics}~\cite{Thurston1994_ProofAndProgress}:
\begin{quote}
``If what we are doing is constructing better ways of thinking, then psychological and social dimensions are essential to a good model for mathematical progress.''\\[4pt]
``[W]e need to pay much more attention to communicating not just our definitions, theorems, and proofs, but also our ways of thinking. We need to appreciate the value of different ways of thinking about the same mathematical structure.''\\[4pt]
``What mathematicians most wanted and needed from me was to learn my ways of thinking, and not in fact to learn my proof of the geometrization conjecture for Haken manifolds.''
\end{quote}

Terence Tao echoed the same pluralism in \emph{What is Good Mathematics?}~\cite{Tao2007_GoodMathematics}, examining why four radically different proofs of Szemer\'edi's theorem were each transformative:
\begin{quote}
``To summarise so far, four parallel proofs of Szemer\'edi's theorem have been achieved; one by direct combinatorics, one by ergodic theory, one by hypergraph theory, and one by Fourier analysis and additive combinatorics. Even with so many proofs, there was still a sense that our understanding of this result was still incomplete; for instance, none of the approaches were powerful enough to detect progressions in the primes, mainly because of the sparsity of the prime sequence.''
\end{quote}
Reflecting more recently on automated tools and AI-driven problem solving, Tao warned that brute-force solution hunting risks obscuring the very geometry that guides mathematical progress:
\begin{quote}
``In most cases in pure mathematics, the problems are posed not because we desperately want the solution to these problems in and of themselves, but because we have seen from past experience that human-directed efforts to solve these problems tend to spur further development of the field through the efforts to solve such problems, and then to digest any partial or complete solutions that emerge for further insights.''~\cite{Tao2026_MathstodonSep3}\\[4pt]
``Every new advance in mathematics, whether it comes from technique, technology, or infrastructure (such as access to libraries of past literature) reduces the difficulty of solving problems. This is generally a good thing; but it comes at the cost of flattening out the difficulty landscape of a field, to the point where one can no longer discern its geometry to the extent that promising questions can be extracted within the range of applicability of the tool.''~\cite{Tao2026_MathstodonSep8}
\end{quote}

The human strategy of carrying transferable conceptual machinery across a landscape of problems—as opposed to hammering every heuristic against a single isolated target until it yields—was memorably captured by Gian-Carlo Rota recounting Richard Feynman's research habit~\cite{Rota1997_TenLessons} (and resonates with Freeman Dyson's metaphor of high-flying ``birds'' surveying mathematical \emph{vistas}~\cite{Dyson2009_BirdsAndFrogs}):
\begin{quote}
``Richard Feynman was fond of giving the following advice on how to be a genius. You have to keep a dozen of your favorite problems constantly present in your mind, although by and large they will lay in a dormant state. Every time you hear or read a new trick or a new result, test it against each of your twelve problems to see whether it helps. Every once in a while there will be a hit, and people will say: `How did he do it? He must be a genius!'\,''
\end{quote}

\paragraph{String Matching as a Vistas Case Study.}
Exact string matching is an ideal laboratory for this methodology. Knuth, Morris, and Pratt~\cite{KnuthMorrisPratt1977} and Boyer and Moore~\cite{BoyerMoore1977} gave rock-solid proofs of their algorithms in 1977, and standard textbooks such as Cormen, Leiserson, Rivest, and Stein (CLRS)~\cite{CLRS2009} present them cleanly. Yet treating KMP and Boyer--Moore as isolated clever constructions obscures why they behave so differently, why standard Boyer--Moore loses linear worst-case time on overlapping matches while KMP keeps it automatically, and what happens when literal characters are generalized to character classes or arbitrary regular expressions.

In this paper we apply one conceptual lens—\emph{path-sensitive information propagation} over a powerset knowledge lattice $\Klat = (\Pow(\Sig), \subseteq)$, motivated by binding-time improvement of a naive sliding single-window FSM runner—to an entire family of pattern-matching problems across four historically distinct communities (program specialization, classical stringology, indeterminate/degenerate strings, and derivative-based regular-expression matching). While individual specialization steps for KMP and Boyer--Moore~\cite{ConselDanvy1989,GluckKlimov1993_OccamsRazor,SorensenGluckJones1996,AmtoftConselDanvyMalmkjaer2002,Rohde2005_MeasuringInfoPropagation,DanvyRohde2006}, algorithms for indeterminate strings~\cite{HolubSmythWang2008_IndeterminateStrings,Dehghani2025_IndeterminateKMPBM}, and symbolic derivative engines~\cite{OwensReppyTuron2009,DAntoniVeanes2017_SymbolicAutomata,Moseley2023_DerivativeRegexPLDI} have each been studied in their own traditions, placing them under one mechanized lattice framework both clarifies their shared geometry and uncovers an exact Myhill--Nerode characterization of when $(N+1)$-state forward KMP survives character-class alternation.

\paragraph{Contributions.}
\begin{enumerate}[leftmargin=1.5em]
\item \textbf{Unified Lattice Framework (Section~\ref{sec:setup}):} We formulate naive all-matches scanning over dual single-window FSMs ($\Mfwd$ and $\Mret$) and track branch-refined buffer knowledge $\Gamma : \mathbb{N} \to \Pow(\Sig)$ via a three-way \emph{Specialization Trichotomy} (Statically True, Statically False, Residual Dynamic), connecting offline binding-time improvement to online driving and Generalized Partial Computation.
\item \textbf{Forward Duality $\leadsto$ Constructive Weak \& Strong KMP and $2M$ Linear Time (Section~\ref{sec:forward}, Theorems~\ref{thm:weak-kmp}--\ref{thm:kmp-complexity}):} Positive-only static replay derives Weak KMP ($\pi$, with mechanized shift minimality), unifying failure and post-match continuation ($n=N$); adding negative mismatch knowledge ($\Sig \setminus \{P[n]\}$) constructively synthesizes Strong KMP's $\nxt$ table (including $\nxt(q) = -1$ direct cursor advance). Both executable runners are verified for all-matches exactness and the $\le 2M$ comparison bound via $\Phi(t,q) = 2(M-t) + q$.
\item \textbf{Retrograde Duality $\leadsto$ Precomputed Boyer--Moore, Horspool, and Galil-BM (Section~\ref{sec:retrograde}, Theorems~\ref{thm:retro-bm}--\ref{thm:retro-memory}):} Projecting $\Gamma$ into color-coded positive suffix, negative mismatch, and observed-character components derives Weak/Strong Good-Suffix, Extended and Horspool Bad-Character shifts (with mechanized shift minimality and materialized $O(N+|\Sig|)$ and $O(N|\Sig|)$ precomputed tables), and the sound bound $\max(s_{\mathrm{sgs}}, s_{\mathrm{bc}})$. A $2 \times 2$ \emph{Direction $\times$ Memory Policy} analysis explains why forward stepping is automatically $O(M)$ whereas retrograde stepping splits into forgetful ($\Theta(MN)$) vs.\ memory-preserving execution ($O(M)$), mechanized for post-match Galil prefix memory (\AgdaId{runGalilBM}) and illustrated on $P = \texttt{a}^4$, $B = \texttt{a}^{20}$ by a kernel-checked $68$-vs.-$20$ comparison witness.
\item \textbf{Exact 4-Way Characterization of $(N+1)$-State Class-KMP (Section~\ref{sec:classes}, Theorems~\ref{thm:class-kmp-iff}--\ref{thm:class-bm}):} For $\varepsilon$-free character-class sequences $R = C_0 \cdots C_{N-1}$ ($\emptyset \neq C_i \subseteq \Sig$), we prove a universal $N+1$ DFA state lower bound and a constructive 4-way equivalence: $R$ is \emph{forward-BTA-clean} $\iff$ Indeterminate Case~3 \emph{never} occurs at any $(n, s)$ $\iff$ $R$ admits an $(N+1)$-state Class-KMP DFA $\iff |\mathrm{MinDFA}(\Sig^* \cdot R)| \le N+1$. Every non-clean pattern requires $\ge N+2$ DFA states (with mechanized $2^N$ lower bounds for both $\{\texttt{a}\}\Sig^{N-1}$ and arbitrary strictly growing chains), whereas forgetful retrograde \emph{Class-BM} applies to \emph{arbitrary} character-class sequences in $O(N+|\Sig|)$ table space (\AgdaId{CompactBMTable}).
\item \textbf{General $\varepsilon$-Free Regular Expressions and Sharp Positional Envelopes (Section~\ref{sec:general-re}, Lemma~\ref{lem:eps-threshold} and Theorem~\ref{thm:general-re}):} Pushing to Kleene star, we relate forward match-end detection via Brzozowski derivatives $D_u(\Sig^* \cdot R)$ to retrograde match-start filtering anchored at $L = \minLen(R) \ge 1$ ($\varepsilon \notin \Lang(R)$), prove BNDM factor-refutation soundness, and mechanize \emph{both} a fast syntactic envelope $\firstAt(R, i)$ (honestly characterized as a sound over-approximation) and an iterated-derivative envelope $\exactAt(R, i)$ proved \emph{both sound and sharp}.
\item \textbf{Self-Contained \SafeFlags{} Agda 2.9.0 Mechanization \& Scope Audit (Section~\ref{sec:mechanization}):} We provide 6,342 lines across 10 self-contained Agda modules (zero postulates, zero holes, zero termination pragmas, zero external dependencies), accompanied by an explicit audit table distinguishing mechanized runners, constructive proofs, soundness lemmas, and unmechanized prose context.
\end{enumerate}

\section{Dual Naive FSMs and the Path-Sensitive Binding-Time Lattice}
\label{sec:setup}

\begin{table}[t!]
\centering
\small
\begin{tabular}{@{}lll@{}}
\toprule
\textbf{Lattice Element $\Gamma(i)$} & \textbf{Specialization Role} & \textbf{Origin in FSM Stepping} \\
\midrule
$\Sig$ ($\top$) & Dynamic ($\mathsf{D}$) & Uninspected buffer cell \\
$\{P[j]\}$ & Static literal ($\mathsf{S}$) & Positive literal match ($B[i] = P[j]$) \\
$\{c\}$ & Bounded static variation & Observed dynamic character ($c = B[i]$) at mismatch \\
$\Sig \setminus C$ & Negatively refined & Failed guard ($B[i] \notin C$) \\
$C$ ($1 < |C| < |\Sig|$) & Partially static set & Positive character-class match ($B[i] \in C$) \\
$\emptyset$ ($\bot$) & Contradiction & Unreachable path (statically pruned) \\
\bottomrule
\end{tabular}
\caption{Unified powerset knowledge lattice $\Klat = (\Pow(\Sig), \subseteq)$ implemented in \AgdaId{Lattice.agda}.}
\label{tab:lattice}
\end{table}

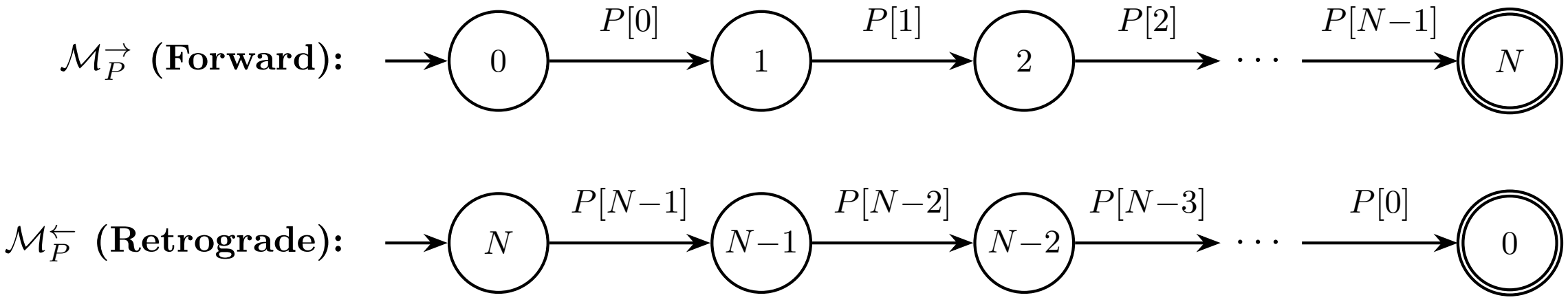
\begin{figure}[t!]
\centering
\begin{tikzpicture}[
  >=Stealth,
  initial text=,
  initial distance=0.6cm,
  every initial by arrow/.style={->, thick},
  state/.style={circle, draw, thick, minimum size=9.5mm, inner sep=1pt, font=\footnotesize}
]
  \node[font=\small\bfseries, anchor=east] (flab) at (-1.35, 0) {$\Mfwd$ (Forward):};
  \node[state, initial] (f0) at (0, 0) {$0$};
  \node[state, right=1.55cm of f0] (f1) {$1$};
  \node[state, right=1.55cm of f1] (f2) {$2$};
  \node[right=1.40cm of f2, font=\normalsize] (fdots) {$\cdots$};
  \node[state, accepting, right=1.50cm of fdots] (fn) {$N$};
  \draw[->, thick] (f0) -- node[above=2pt, font=\footnotesize] {$P[0]$} (f1);
  \draw[->, thick] (f1) -- node[above=2pt, font=\footnotesize] {$P[1]$} (f2);
  \draw[->, thick] (f2) -- node[above=2pt, font=\footnotesize] {$P[2]$} (fdots);
  \draw[->, thick] (fdots) -- node[above=2pt, font=\footnotesize] {$P[N{-}1]$} (fn);

  \node[font=\small\bfseries, anchor=east] (rlab) at (-1.35, -1.75) {$\Mret$ (Retrograde):};
  \node[state, initial] (rn) at (0, -1.75) {$N$};
  \node[state, right=1.55cm of rn] (rn1) {$N{-}1$};
  \node[state, right=1.55cm of rn1] (rn2) {$N{-}2$};
  \node[right=1.40cm of rn2, font=\normalsize] (rdots) {$\cdots$};
  \node[state, accepting, right=1.50cm of rdots] (r0) {$0$};
  \draw[->, thick] (rn) -- node[above=2pt, font=\footnotesize] {$P[N{-}1]$} (rn1);
  \draw[->, thick] (rn1) -- node[above=2pt, font=\footnotesize] {$P[N{-}2]$} (rn2);
  \draw[->, thick] (rn2) -- node[above=2pt, font=\footnotesize] {$P[N{-}3]$} (rdots);
  \draw[->, thick] (rdots) -- node[above=2pt, font=\footnotesize] {$P[0]$} (r0);
\end{tikzpicture}
\caption{The two dual single-window recognizers for pattern $P[0 \dots N)$. Both are driven by the identical naive sliding all-matches runner over candidate start positions $w = 0, 1, \dots, M - N$; missing transitions fail to $\bot$ and restart on $w + 1$.}
\label{fig:dual-fsms}
\end{figure}

To make our unified derivation precise, we begin by fixing the specification of exact all-matches scanning, introducing the two dual single-window automata, and defining the lattice of partial knowledge accumulated during their execution (Table~\ref{tab:lattice} and Figure~\ref{fig:dual-fsms}).

Let $\Sig$ be a finite alphabet, $B : \mathbb{N} \to \Sig$ a dynamic input buffer inspected on the finite prefix $B[0 \dots M)$ of length $|B| = M$, and $P = P[0] P[1] \cdots P[N-1] \in \Sig^N$ ($|P| = N \ge 1$) a static pattern. Our specification is the exact set of \emph{all} match start indices, including overlapping matches:
\[
\Matches(P, B, M) = \{\, w \in \mathbb{N} \mid w + N \le M \;\land\; \forall i < N,\; B[w + i] = P[i] \,\}.
\]
More generally, for a character-class pattern $R = C_0 C_1 \cdots C_{N-1}$ with $\emptyset \neq C_i \subseteq \Sig$, we write $\mathrm{CMatchAt}(R, B, w)$ for $\forall i < N,\; B[w + i] \in C_i$, recovering exact strings via singleton classes $C_i = \{P[i]\}$.

\subsection{Two Directions of Single-Window FSM Stepping}

A single window $B[w \dots w+N)$ can be tested against $P[0 \dots N)$ in two natural orders, giving rise to two dual single-window finite-state recognizers (Figure~\ref{fig:dual-fsms}):
\begin{itemize}[leftmargin=1.5em]
\item \textbf{Forward FSM $\Mfwd$:} States $\{0, 1, \dots, N\}$, start state $0$, accepting state $N$, and transition $\delta^{\rightarrow}(q, a) = q + 1$ if $a = P[q]$ else $\bot$. At window $w$, it steps left-to-right across $B[w], B[w+1], \dots, B[w+N-1]$.
\item \textbf{Retrograde FSM $\Mret$:} States $\{N, N-1, \dots, 0\}$, start state $N$, accepting state $0$, and transition $\delta^{\leftarrow}(j, a) = j - 1$ if $a = P[j-1]$ else $\bot$. State $j$ records that the suffix $P[j \dots N)$ matched $B[w+j \dots w+N)$. At window $w$, it steps right-to-left from $B[w+N-1]$ down to $B[w]$.
\end{itemize}

The \emph{naive sliding all-matches runner} iterates over $w = 0, 1, \dots, M-N$, executes $\Mfwd$ (or $\Mret$) on $B[w \dots w+N)$, emits $w$ upon reaching the accepting state, and in \emph{either} outcome—mismatch or full acceptance—restarts the FSM from its initial state on the next window $B[w+1 \dots w+1+N)$.

Why must the runner advance by only one character to $w+1$ even after a complete match at $w$, rather than jumping ahead to $w+N$? Because the all-matches specification must also detect matches that begin \emph{within} an already-discovered match whenever the pattern overlaps itself. Consider, for example, $P = \texttt{aa}$ and $B = \texttt{aaaa}$ ($N = 2$, $M = 4$): matches occur across all three character-index spans $(0,1)$, $(1,2)$, and $(2,3)$ (start offsets $w = 0, 1, 2$), not merely the non-overlapping spans $(0,1)$ and $(2,3)$. Restarting at $w+1$ ensures that no overlapping occurrence is missed, and—crucially for our derivation—makes post-match continuation and mismatch recovery instances of the \emph{exact same} shift-and-replay step.

\subsection{From Binding-Time Improvement to Path-Sensitive Information Propagation}

Let $w \in \{0, \dots, |B| - |P|\}$ denote the candidate start index of an attempt to match $P$ starting at character $B[w]$ (where $|B| = M$ and $|P| = N$). In classical offline partial evaluation~\cite{JonesGomardSestoft1993}, binding-time analysis (BTA) assigns each variable a value in the two-point lattice $\mathbf{BT}_2 = \{\mathsf{S} \sqsubseteq \mathsf{D}\}$. Under $\mathbf{BT}_2$, $P$ is static ($\mathsf{S}$) and $B$ is dynamic ($\mathsf{D}$), so every guard $B[w+q] = P[q]$ is classified $\mathsf{D}$—even when the runner restarts at $w+1$ over buffer cells that run~$w$ just inspected! Achieving KMP in an offline specializer such as Mix or Similix therefore requires a manual \emph{binding-time improvement} that stages the matched prefix into static context~\cite{ConselDanvy1989,AmtoftConselDanvyMalmkjaer2002}.

In the program-specialization literature, propagating the logical consequences of earlier dynamic tests along execution branches is formalized by online \emph{information propagation}—as in Generalized Partial Computation (GPC)~\cite{FutamuraNogi1988}, driving and perfect supercompilation~\cite{Turchin1986_Supercompiler,GluckKlimov1993_OccamsRazor,SorensenGluckJones1996,SecherSorensen2000_PerfectSupercompilation}, Rohde's information-propagation hierarchy~\cite{Rohde2005_MeasuringInfoPropagation}, and abstract interpretation over concrete value sets. Because our starting intuition is binding-time improvement of the restarted FSM run—upgrading buffer cells inspected during run~$w$ from unknown ($\mathsf{D}$) to statically constrained inputs for run~$w+s$—we retain the phrase \emph{path-sensitive BTA} as shorthand for specialization over a \emph{path-sensitive knowledge environment}
\[
\Gamma : \mathbb{N} \to \Klat, \qquad \Klat = (\Pow(\Sig), \subseteq),
\]
where $\Gamma(i) \subseteq \Sig$ denotes the set of symbols still statically possible at buffer index $i$ (Table~\ref{tab:lattice}). A buffer $B$ \emph{satisfies} $\Gamma$, written $\mathrm{Sat}(B, \Gamma)$, if $B[i] \in \Gamma(i)$ for all $i \in \mathbb{N}$.

Executing a runtime guard $B[i] \in C$ refines $\Gamma$ at index $i$ via set intersection: $\Gamma_{\top}(i) = \Gamma(i) \cap C$ on the true branch and $\Gamma_{\bot}(i) = \Gamma(i) \cap (\Sig \setminus C)$ on the false branch. Replaying a restarted FSM at a shifted window $w + s$ against $\Gamma$ classifies every guard $B[i] \in C$ by a three-way \emph{Specialization Trichotomy}:
\begin{enumerate}[leftmargin=1.5em]
\item \textbf{Statically True (Fast-Forward):} $\Gamma(i) \subseteq C \implies B[i] \in C$ without reading $B[i]$ (\AgdaId{bta-\allowbreak fast-\allowbreak forward}).
\item \textbf{Statically False (Refuted):} $\Gamma(i) \cap C = \emptyset \implies B[i] \notin C$, pruning the candidate window statically (\AgdaId{bta-refuted}).
\item \textbf{Residual Dynamic Test:} $\emptyset \subsetneq \Gamma(i) \cap C \subsetneq \Gamma(i)$ --- requires runtime inspection. \emph{(Note: during static replay across the already-matched prefix of a literal pattern, Case~3 never occurs---see both the weak and strong specializations in Theorems~\ref{thm:weak-kmp} and~\ref{thm:strong-kmp} below; replay resolves every previously matched cell via Cases~1--2 and stops cleanly at the frontier element $B[w+n]$, whereas genuine Case~3 replay branching first arises for partially overlapping character classes in Section~\ref{sec:classes}.)}
\end{enumerate}

\section{Forward Stepping Yields KMP}
\label{sec:forward}

We first apply the knowledge lattice $\Klat$ to the forward recognizer $\Mfwd$. Suppose the attempt at window $w$ steps left-to-right from state $0$ and halts at state $n \in \{0, \dots, N\}$:
\begin{itemize}[leftmargin=1.5em]
\item On a \textbf{mismatch} ($0 \le n < N$, where $B[w+n] \neq P[n]$), the path environment has been refined to $\Gamma(w+j) = \{P[j]\}$ for $0 \le j < n$, $\Gamma(w+n) = \Sig \setminus \{P[n]\}$, and $\Gamma(t) = \Sig$ for $t > w+n$.
\item On a \textbf{full match} ($n = N$), $w$ is emitted, and $\Gamma(w+j) = \{P[j]\}$ for $0 \le j < N$ while $\Gamma(w+N) = \Sig$ remains uninspected.
\end{itemize}

\begin{figure}[t!]
\centering
\begin{tikzpicture}[>=Stealth, font=\footnotesize]
  \node[anchor=east, font=\footnotesize\bfseries] at (1.1, 2.32) {Window $w$:};
  \fill[posfill] (1.3, 2.0) rectangle (7.3, 2.65);
  \draw[thick, posline] (1.3, 2.0) rectangle (7.3, 2.65);
  \node at (4.3, 2.32) {known prefix $B[w \dots w{+}n) = P[0 \dots n)$};

  \fill[negfill] (7.3, 2.0) rectangle (8.6, 2.65);
  \draw[thick, negline] (7.3, 2.0) rectangle (8.6, 2.65);
  \node[negline, font=\scriptsize\bfseries] at (7.95, 2.32) {$\neq P[n]$};

  \draw[thick, dashed, gray!70] (8.6, 2.0) rectangle (10.6, 2.65);
  \node[gray!75!black, font=\scriptsize] at (9.6, 2.32) {uninspected};

  \draw[decorate, decoration={brace, amplitude=4pt}, thick, gray!75!black]
    (1.3, 2.8) -- node[above=4pt, font=\scriptsize] {refuted shifts $1 \le r < s^*$ pruned statically; jump by $s^*$} (3.7, 2.8);

  \draw[densely dashed, thick, posline!70!black] (7.3, 2.0) -- (7.3, 0.45);

  \node[anchor=east, font=\footnotesize\bfseries] at (3.5, 1.07) {Window $w{+}s^*$:};
  \fill[posfill] (3.7, 0.75) rectangle (7.3, 1.4);
  \draw[thick, posline] (3.7, 0.75) rectangle (7.3, 1.4);
  \node at (5.5, 1.07) {prefix $P[0 \dots q)$};

  \draw[thick] (7.3, 0.75) rectangle (8.6, 1.4);
  \node[font=\scriptsize\bfseries] at (7.95, 1.07) {$P[q]{?}$};

  \draw[thick, dashed, gray!70] (8.6, 0.75) rectangle (13.0, 1.4);
  \node[gray!75!black, font=\scriptsize] at (10.8, 1.07) {remaining pattern $P[q{+}1 \dots N)$};

  \draw[->, very thick, posline] (3.7, 0.38) --
    node[below=3pt, font=\scriptsize\bfseries, posline, align=center]
      {compile-time fast-forward\\[-1pt]$0 \leadsto q = n{-}s^*$ {\normalfont\scriptsize (zero buffer reads)}}
    (7.25, 0.38);

  \draw[<-, thick, negline] (7.95, 0.72) -- (7.95, 0.18) -- (8.35, 0.18)
    node[right=2pt, font=\scriptsize, negline]
      {resume at frontier $B[w{+}n] \stackrel{?}{=} P[q]$};

  \path (0, -0.65);
\end{tikzpicture}
\caption{Forward specialization ($\Mfwd$): shifting right by $s^*$ places the already-matched block onto the \emph{left starting boundary} of window $w+s^*$, letting the runner avoid restarting $P$ at state $0$ and instead fast-forward directly to state $q = n - s^*$ at the frontier buffer element $B[w+n]$.}
\label{fig:forward-bta}
\end{figure}
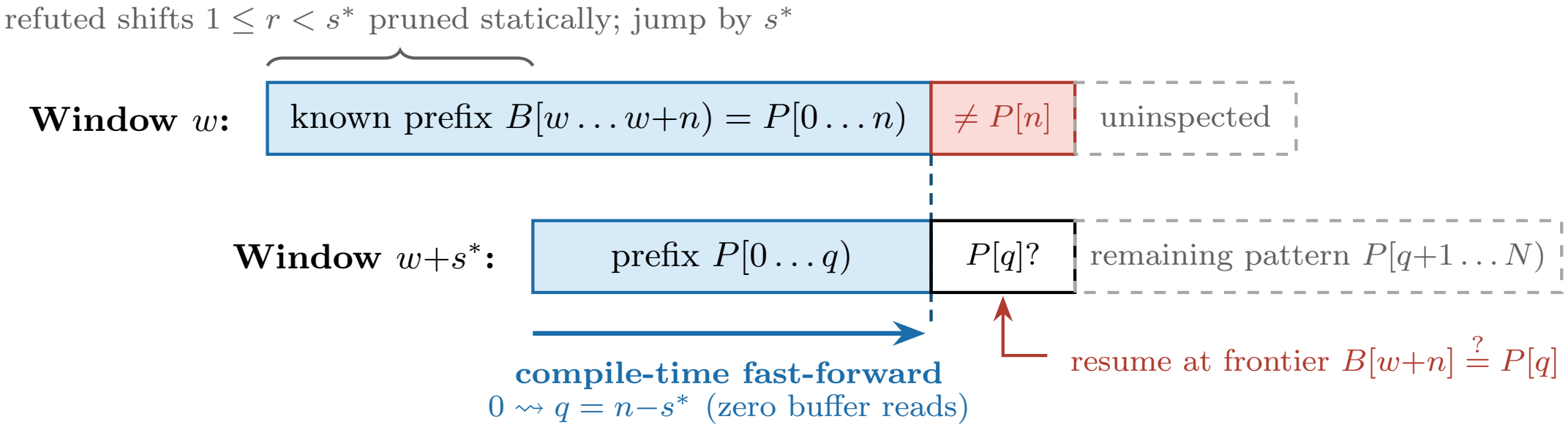

In words, consider why the naive runner is wasteful here and how $\Gamma$ transforms it (Figure~\ref{fig:forward-bta}). Upon halting at $B[w+n]$, the naive runner backs the buffer cursor all the way up to $w+1$ and restarts $\Mfwd$ at state~$0$, re-comparing buffer characters $B[w+1], \dots, B[w+n-1]$ whose exact identities are \emph{already known} in $\Gamma$ from the successful transitions of run~$w$. Under path-sensitive BTA, we never back up in $B$ and never need to step through $P$ from index~$0$ again at runtime:
\begin{enumerate}[leftmargin=1.5em]
\item For any candidate shift $s \in \{1, \dots, n\}$, if the known substring $P[s \dots n)$ disagrees with the pattern prefix $P[0 \dots n-s)$ at any offset $i < n - s$, then $\Gamma(w+s+i) \cap \{P[i]\} = \{P[s+i]\} \cap \{P[i]\} = \emptyset$ (Case~2), so window $w+s$ is statically refuted and skipped altogether.
\item At the first surviving shift $s^*$, every offset $0 \le i < n - s^*$ satisfies $\{P[s^*+i]\} = \{P[i]\}$ (Case~1). Rather than restarting $\Mfwd$ at state~$0$ and stepping through those $n - s^*$ known characters one by one, the specialized runner \emph{fast-forwards} across them at compile time and jumps directly to state $q = n - s^*$ at the \emph{current} frontier buffer element $B[w+n]$ waiting for the next dynamic input.
\end{enumerate}

Because we can replay candidate shifts using either positive match knowledge alone or positive and negative knowledge together, forward specialization naturally separates into three clean theorems: Weak KMP, Strong KMP, and end-to-end linear-time complexity.

We start with positive knowledge alone ($\Gamma_{\mathrm{pos}}$), which applies uniformly whether run~$w$ ended in a mismatch ($1 \le n < N$) or a full match ($n = N$), thereby recovering the textbook prefix function $\pi$~\cite{CLRS2009}.

\begin{theorem}[Weak KMP from Positive Knowledge --- Prefix Function $\pi$]
\label{thm:weak-kmp}
Let $1 \le n \le N$, and retain only positive match knowledge $\Gamma_{\mathrm{pos}}(w+j) = \{P[j]\}$ for $0 \le j < n$ (with $\Gamma_{\mathrm{pos}}(t) = \Sig$ elsewhere). For every candidate shift $s \in \{1, \dots, n\}$, static replay of $\Mfwd$ across the known overlap $B[w+s \dots w+n)$ inspects only singleton entries, so Case~3 never occurs, and shift $s$ survives if and only if $P[0 \dots n-s) = P[s \dots n)$. Letting $s^*$ be the smallest surviving shift defines
\[
\pi(n) \;=\; n - s^* \;=\; \max\{\, q \in [0, n) \mid P[0 \dots q) = P[n-q \dots n) \,\}.
\]
Every intermediate window $w + r$ ($1 \le r < s^*$) cannot match $P$, and at window $w + s^*$ the recognizer fast-forwards from state~$0$ directly to state $q = \pi(n)$ at the unchanged buffer cursor $t = w + n$. In particular, post-match continuation ($n = N$) uses the identical transition $q \leftarrow \pi(N)$.
\end{theorem}

\begin{proof}[Proof Sketch (Mechanized in \AgdaId{ForwardKMP.agda})]
In \AgdaId{exact-string-is-forward-bta-clean}, candidate shifts $s = 1, \dots, n$ are tested constructively in increasing order. For any $1 \le r < s^*$, an explicit offset $i < n - r$ satisfies $P[r+i] \neq P[i]$, so $\Gamma_{\mathrm{pos}}(w+r+i) \cap \{P[i]\} = \emptyset$ and \AgdaId{forward-refuted-no-match} rules out a match at $w+r$. At $s^*$, \AgdaId{forward-subsumed-fast-forward} certifies $B[(w+s^*)+i] = P[i]$ for all $i < \pi(n)$, and \AgdaId{clean-shift-minimal} proves that $s^*$ is never refuted and satisfies $s^* \le s'$ for every non-refuted shift $s' \ge 1$ (guaranteeing maximality of $\pi(n) = n - s^*$).
\end{proof}

When run~$w$ stops because of a \emph{mismatch} at $n < N$, Weak KMP leaves one further piece of static information unused: we also know $B[w+n] \neq P[n]$. If the fast-forwarded state $q = \pi(n)$ happens to expect the very same character ($P[q] = P[n]$), jumping to $q$ will immediately fail on $B[w+n]$ at runtime! Propagating the negative refinement $\Gamma(w+n) = \Sig \setminus \{P[n]\}$ prunes all such borders at compile time and yields Knuth, Morris, and Pratt's stronger failure table $\nxt$~\cite{KnuthMorrisPratt1977}.

\begin{theorem}[Strong KMP from Positive and Negative Knowledge --- Failure Table $\nxt$]
\label{thm:strong-kmp}
At a mismatch state $0 \le n < N$ under the full environment $\Gamma$ (with $\Gamma(w+j) = \{P[j]\}$ for $j < n$ and $\Gamma(w+n) = \Sig \setminus \{P[n]\}$), testing the frontier guard $B[w+n] = P[q]$ ($q = n - s$) statically refutes via Case~2 every surviving positive border $q$ that satisfies $P[q] = P[n]$. Iterating positive-and-negative refutation yields
\[
\nxt(n) \;=\; \max\bigl(\{-1\} \cup \{\, q \in [0, n) \mid P[0 \dots q) = P[n-q \dots n) \;\land\; P[q] \neq P[n] \,\}\bigr).
\]
If $\nxt(n) = q \ge 0$, all shifts $1 \le r < n - q$ are soundly skipped and execution resumes in state $q$ at cursor $t = w + n$; if $\nxt(n) = -1$, all shifts $1 \le r \le n$ (including $w+n$ itself) are statically refuted, and execution jumps directly to state~$0$ at the next buffer element $t = w + n + 1$.
\end{theorem}

\begin{proof}[Proof Sketch (Mechanized in \AgdaId{ForwardKMP.agda})]
The synthesizer \AgdaId{buildStrongForwardResult} (which populates the table \AgdaId{buildStrongKMPTable}) scans candidate shifts $s = 1, \dots, n$ constructively: whenever $P[n-s] = P[n]$, $\Gamma(w+n) \cap \{P[n-s]\} = \emptyset$ and \AgdaId{forward-neg-refuted-no-match} refutes window $w + s$. The first surviving shift returns \AgdaId{land}, carrying both positive subsumption and a constructive proof of $\neg(P[n-s] = P[n])$; if every $1 \le s \le n$ is refuted (including $n = 0$, or $q = 0$ when $P[0] = P[n]$), it returns \AgdaId{resetAll} ($\nxt(n) = -1$), advancing directly to $w+n+1$ in state~$0$.
\end{proof}

Finally, because neither Weak nor Strong KMP ever moves the buffer cursor $t$ backward—and every step that holds $t$ fixed strictly decreases the automaton state $q$—both table synthesizers drive executable all-matches runners with a tight $2M$ comparison bound.

\begin{theorem}[End-to-End Exactness and $2M$ Amortized Comparison Bound]
\label{thm:kmp-complexity}
For every pattern $P$ of length $N \ge 1$ and buffer $B$ of length $M$, both the Weak-KMP runner \AgdaId{runClassKMP} and the Strong-KMP runner \AgdaId{runStrongKMP} (\AgdaId{runExactStrongKMP}) emit precisely $\Matches(P, B, M)$ (\AgdaId{kmp-exact-all-matches}, \AgdaId{strong-kmp-exact-all-matches}) and perform at most $2M$ character comparisons (\AgdaId{kmp-linear-time-bound}, \AgdaId{strong-kmp-linear-time-bound}).
\end{theorem}

\begin{proof}[Proof Sketch (Mechanized in \AgdaId{ComplexityAndRunners.agda})]
Exactness combines the soundness of skipped windows (including the multi-window jump $(t, q) \mapsto (t+1, 0)$ on \AgdaId{resetAll}) with preservation of the prefix invariant $B[t - q \dots t) = P[0 \dots q)$ across character matches, post-match continuation $q \leftarrow \pi(N)$, and failure jumps. Assigning potential
\[
\Phi(t, q) \;=\; 2(M - t) + q
\]
gives $\Phi(0, 0) = 2M$, and every comparison strictly decreases $\Phi$:
(i)~non-final match $(t, q) \mapsto (t+1, q+1)$ drops $\Phi$ by $1$;
(ii)~final match ($q + 1 = N$) transitioning to $(t+1, \pi(N))$ drops $\Phi$ by at least $2$;
(iii)~mismatch at $q = 0$ or Strong-KMP \AgdaId{resetAll} ($\nxt(q) = -1$) advances to $(t+1, 0)$, dropping $\Phi$ by $2 + q \ge 2$; and
(iv)~in-place fallback $(t, q) \mapsto (t, q')$ ($q' < q$) drops $\Phi$ by $q - q' \ge 1$. On $P = \texttt{aaab}$ and $B = \texttt{aacaaab}$ ($M = 7$), Agda's kernel verifies via \texttt{refl} that \AgdaId{resetAll} at $q = 2$ lowers comparisons from $9$ in Weak KMP (\AgdaId{weak-kmp-aaab-comps-9}) to $7 = M$ in Strong KMP (\AgdaId{strong-kmp-aaab-comps-7}).
\end{proof}

\section{Retrograde Stepping Yields Boyer--Moore and Galil/Turbo-BM}
\label{sec:retrograde}

Having seen forward stepping specialize directly to KMP, we turn to its mirror image: specializing the retrograde recognizer $\Mret$. Before doing so, we resolve a natural question of algorithmic taxonomy: \emph{Karp--Rabin}~\cite{KarpRabin1987} is not an FSM-stepping specialization at all—it replaces character-by-character state transitions with an algebraic rolling-hash homomorphism $h : \Sig^N \to \mathbb{Z}_p$ and verifies hash hits naively. The true retrograde FSM-stepping dual of KMP is \textbf{Boyer--Moore}~\cite{BoyerMoore1977}.

Suppose $\Mret$ starts at the right edge of window $w$, matches the suffix $B[w+k+1 \dots w+N) = P[k+1 \dots N)$, and halts at offset $k$ because $B[w+k] = c \neq P[k]$ (or completes a full match, represented uniformly by $k = -1$). Unlike forward stepping—where we needed only positive prefix knowledge and negative mismatch knowledge—the retrograde path environment decomposes into \emph{three} distinct, color-coded projections:
\begin{itemize}[leftmargin=1.8em, itemsep=4pt]
\item \ColorSwatch{posfill}{posline}\;\textbf{Positive suffix knowledge ($\Gamma_{\mathrm{pos}}$):}
  $\Gamma_{\mathrm{pos}}(w+j) = \{P[j]\}$ for $k < j < N$ (and $\Sig$ elsewhere), recording the matched right-hand suffix $B[w+k+1 \dots w+N)$.
\item \ColorSwatch{negfill}{negline}\;\textbf{Negative mismatch knowledge ($\Gamma_{\mathrm{neg}}$):}
  $\Gamma_{\mathrm{neg}}(w+k) = \Sig \setminus \{P[k]\}$ for $k \ge 0$ (and $\Sig$ elsewhere), recording that the pattern guard $B[w+k] = P[k]$ failed.
\item \ColorSwatch{obsfill}{obsline}\;\textbf{Observed character knowledge ($\Gamma_{\mathrm{obs}}$):}
  $\Gamma_{\mathrm{obs}}(w+k) = \{c\}$ for $k \ge 0$ (and $\Sig$ elsewhere), recording the actual dynamic character $c = B[w+k]$ read from the buffer at the mismatch site.
\end{itemize}

A candidate shift $s \ge 1$ is consistent with an environment $\Gamma$ if and only if every pattern position $0 \le i < N$ satisfies $\{P[i]\} \cap \Gamma(w+s+i) \neq \emptyset$. Testing candidate shifts against each projection individually—and then combining them via lattice meet—derives the entire classical Boyer--Moore family from a single specification.

\begin{theorem}[Retrograde Specialization = Boyer--Moore Family]
\label{thm:retro-bm}
Evaluating candidate shifts $s \ge 1$ against the three projections of $\Gamma$ yields:
\begin{enumerate}[leftmargin=1.5em]
\item \textbf{Weak Good-Suffix ($s_{\mathrm{wgs}}(k)$, from \ColorSwatch{posfill}{posline} $\Gamma_{\mathrm{pos}}$):} The smallest $s \ge 1$ such that $\forall i < N$ with $k < s+i < N$, $P[i] = P[s+i]$ (re-aligning the matched suffix with an occurrence inside $P$, or with a prefix of $P$ when $s > k$). At a full match ($k = -1$), $s_{\mathrm{wgs}}(-1) = N - \pi(N)$, coinciding with KMP's post-match period shift.
\item \textbf{Strong Good-Suffix ($s_{\mathrm{sgs}}(k)$, from \ColorSwatch{posfill}{posline} $\Gamma_{\mathrm{pos}} \sqcap {}$\ColorSwatch{negfill}{negline} $\Gamma_{\mathrm{neg}}$):} Conjoining $\Gamma_{\mathrm{neg}}(w+k) = \Sig \setminus \{P[k]\}$ adds the requirement $s \le k \implies P[k-s] \neq P[k]$—forbidding re-alignments that repeat the mismatched pattern symbol $P[k]$, in exact retrograde duality to Strong KMP's $\nxt$ table.
\item \textbf{Bad-Character ($s_{\mathrm{bc}}(k,c)$, from \ColorSwatch{obsfill}{obsline} $\Gamma_{\mathrm{obs}}$ via bounded static variation~\cite{DanvyRohde2006}):} Tabulating over $c \in \Sig$ yields the smallest $s \ge 1$ such that $s > k$ or $P[k-s] = c$, namely Gusfield's extended rule $s_{\mathrm{bc}}(k, c) = k - \max(\{-1\} \cup \{j < k \mid P[j] = c\})$~\cite{Gusfield1997_StringsTreesSequences} (\AgdaId{buildValidBCShift}, with exactness proved in \AgdaId{buildValidBCShift-minimal}). Relaxing $\{j < k\}$ to $\{j < N\}$ (floored at~$1$) compresses this to Boyer and Moore's classic $O(|\Sig|)$ table. Even more cleanly in our lattice view, because $\Mret$ \emph{always} inspects $B[w+N-1]$ first, $\Gamma(w+N-1) = \{B[w+N-1]\}$ is populated at \emph{every} window outcome (whether mismatch occurs at $k = N-1$, deeper at $k < N-1$, or after a full match); evaluating bad-character refutation solely at $k = N-1$ derives \textbf{Horspool's algorithm}~\cite{Horspool1980} in $O(|\Sig|)$ table space (\AgdaId{horspool-shift-sound}, \AgdaId{runHorspoolBM}, \AgdaId{horspool-bm-exact-all-matches}). (By contrast, \textbf{Sunday's Quick Search}~\cite{Sunday1990_QuickSearch} performs one proactive lookahead read of $B[w+N]$, which still had $\Gamma(w+N) = \Sig$, to refute shifts $1 \le s \le N$.)
\item \textbf{Factored Meet Soundness and Precomputed Tables:} Because $c \neq P[k]$ implies $\{c\} \subseteq \Sig \setminus \{P[k]\}$ (so $\Gamma_{\mathrm{obs}} \sqsubseteq \Gamma_{\mathrm{neg}}$), the optimal shift $s^*(k, c)$ under $\Gamma_{\mathrm{pos}} \sqcap \Gamma_{\mathrm{obs}}$ satisfies
\[
s^*(k, c) \;\ge\; \max\bigl(s_{\mathrm{sgs}}(k),\; s_{\mathrm{bc}}(k, c)\bigr) \;=\; s_{\mathrm{BM}}(k, c),
\]
with exact shift minimality of the good-suffix entry $s_{\mathrm{sgs}}(k)$ (\AgdaId{buildValidSGSShift-minimal}) and the full-match period $s_{\mathrm{wgs}}(-1)$ (\AgdaId{buildValidFullShift-minimal}) verified in \AgdaId{ConstructiveBM.agda}. Materializing $1 + N + |\Sig| = O(N + |\Sig|)$ entries once prior to text scanning (combining the $N$ strong good-suffix entries with the $|\Sig|$ Horspool rightmost-character entries in \AgdaId{CompactBMTable}) drives \AgdaId{runCompactBM} (\AgdaId{compact-bm-exact-all-matches}), while materializing the $O(N|\Sig|)$ extended 2D bad-character table (\AgdaId{PrecomputedBMTable}) drives \AgdaId{runPrecomputedBM} (\AgdaId{precomputed-bm-exact-all-matches}); neither runner even takes \AgdaId{FinEnum} during buffer scanning.
\end{enumerate}
\end{theorem}

\begin{proof}[Proof Sketch (\AgdaId{RetrogradeBM.agda}, \AgdaId{ConstructiveBM.agda})]
By lattice monotonicity, if $\Gamma_1 \sqsupseteq \Gamma_{\mathrm{full}}$ refutes a shift $r$ (i.e., $\exists i < N$ with $\{P[i]\} \cap \Gamma_1(w+r+i) = \emptyset$), then $\Gamma_{\mathrm{full}}$ refutes $r$ as well. Since $\Gamma_{\mathrm{full}} = \Gamma_{\mathrm{pos}} \sqcap \Gamma_{\mathrm{obs}} \sqsubseteq \Gamma_{\mathrm{pos}} \sqcap \Gamma_{\mathrm{neg}}$ and $\Gamma_{\mathrm{full}} \sqsubseteq \Gamma_{\mathrm{obs}}$, any shift $1 \le r < s_{\mathrm{sgs}}(k)$ is refuted by \AgdaId{retro-sgs-refuted-no-match} or \AgdaId{retro-wgs-refuted-no-match}, and any shift $1 \le r < s_{\mathrm{bc}}(k,c)$ is refuted by \AgdaId{retro-bc-refuted-no-match}. Hence no match can occur at $w + r$ for any $1 \le r < \max(s_{\mathrm{sgs}}(k), s_{\mathrm{bc}}(k, c))$.
\end{proof}

\subsection{The Geometric Asymmetry: Boundary vs.\ Interior Residual Knowledge}

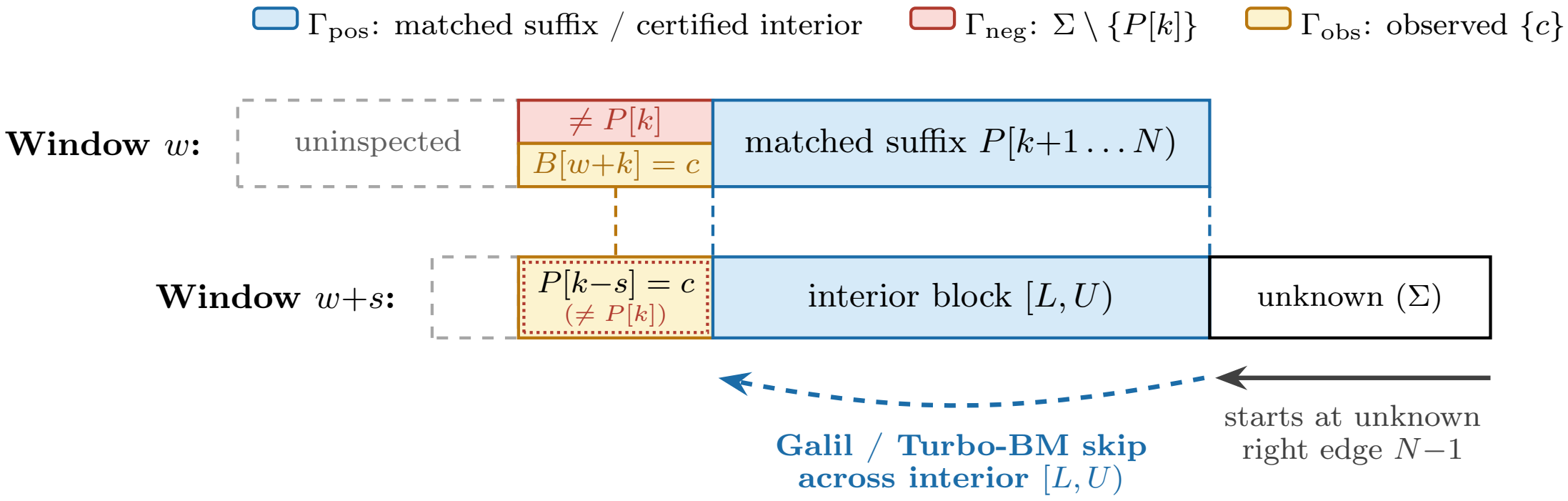
\begin{figure}[t!]
\centering
\begin{tikzpicture}[>=Stealth, font=\footnotesize]
  \node[anchor=west, font=\scriptsize] at (1.4, 3.65) {%
    \ColorSwatch{posfill}{posline}\;$\Gamma_{\mathrm{pos}}$: matched suffix / certified interior \hspace{1.1em}%
    \ColorSwatch{negfill}{negline}\;$\Gamma_{\mathrm{neg}}$: $\Sig \setminus \{P[k]\}$ \hspace{1.1em}%
    \ColorSwatch{obsfill}{obsline}\;$\Gamma_{\mathrm{obs}}$: observed $\{c\}$%
  };

  \node[anchor=east, font=\footnotesize\bfseries] at (1.2, 2.55) {Window $w$:};
  \draw[thick, dashed, gray!70] (1.4, 2.15) rectangle (4.0, 2.95);
  \node[gray!75!black, font=\scriptsize] at (2.7, 2.55) {uninspected};

  \fill[negfill] (4.0, 2.55) rectangle (5.8, 2.95);
  \draw[thick, negline] (4.0, 2.55) rectangle (5.8, 2.95);
  \node[negline, font=\scriptsize\bfseries] at (4.9, 2.75) {$\neq P[k]$};

  \fill[obsfill] (4.0, 2.15) rectangle (5.8, 2.55);
  \draw[thick, obsline] (4.0, 2.15) rectangle (5.8, 2.55);
  \node[obsline!90!black, font=\scriptsize\bfseries] at (4.9, 2.35) {$B[w{+}k] = c$};

  \fill[posfill] (5.8, 2.15) rectangle (10.4, 2.95);
  \draw[thick, posline] (5.8, 2.15) rectangle (10.4, 2.95);
  \node at (8.1, 2.55) {matched suffix $P[k{+}1 \dots N)$};

  \draw[densely dashed, thick, obsline] (4.9, 2.15) -- (4.9, 1.50);
  \draw[densely dashed, thick, posline] (5.8, 2.15) -- (5.8, 1.50);
  \draw[densely dashed, thick, posline] (10.4, 2.15) -- (10.4, 1.50);

  \node[anchor=east, font=\footnotesize\bfseries] at (3.0, 1.12) {Window $w{+}s$:};
  \draw[thick, dashed, gray!70] (3.2, 0.75) rectangle (4.0, 1.50);

  \fill[obsfill] (4.0, 0.75) rectangle (5.8, 1.50);
  \draw[thick, obsline] (4.0, 0.75) rectangle (5.8, 1.50);
  \draw[thick, negline, densely dotted] (4.05, 0.80) rectangle (5.75, 1.45);
  \node[font=\scriptsize, align=center] at (4.9, 1.12) {$P[k{-}s] = c$\\[-2pt]{\tiny\color{negline}($\neq P[k]$)}};

  \fill[posfill] (5.8, 0.75) rectangle (10.4, 1.50);
  \draw[thick, posline] (5.8, 0.75) rectangle (10.4, 1.50);
  \node at (8.1, 1.12) {interior block $[L, U)$};

  \draw[thick] (10.4, 0.75) rectangle (13.0, 1.50);
  \node[font=\scriptsize] at (11.7, 1.12) {unknown ($\Sig$)};

  \draw[->, very thick, black!75] (13.0, 0.38) --
    node[below=3pt, font=\scriptsize, align=center] {starts at unknown\\[-1pt]right edge $N{-}1$}
    (10.45, 0.38);

  \draw[->, very thick, dashed, posline] (10.35, 0.38) to[bend left=11]
    node[below=3pt, font=\scriptsize\bfseries, posline, align=center]
      {Galil / Turbo-BM skip\\[-1pt]across interior $[L, U)$}
    (5.85, 0.38);

  \path (0, -0.70);
\end{tikzpicture}
\caption{Retrograde specialization ($\Mret$) using the three color-coded projections of Section~\ref{sec:retrograde}. At buffer index $w+k$, $\Gamma_{\mathrm{neg}}$ forbids $P[k{-}s] = P[k]$ and $\Gamma_{\mathrm{obs}}$ aligns $P[k{-}s] = c$, while $\Gamma_{\mathrm{pos}}$ projects the matched suffix into an \emph{interior} interval $[L, U)$ behind uninspected right-edge cells.}
\label{fig:retro-bta}
\end{figure}

Comparing Figure~\ref{fig:forward-bta} with Figure~\ref{fig:retro-bta} now answers a classic puzzle: why is forward specialization automatically linear time $O(M)$, whereas standard Boyer--Moore degrades to $\Theta(MN)$ on repetitive all-matches inputs (such as $P = \texttt{a}^N$ in $B = \texttt{a}^M$)? Our lattice view gives a one-sentence geometric answer:
\begin{quote}
\emph{Shifting the window right by $s$ places the statically known block onto the \textbf{starting boundary} $[0, n-s)$ of the new window in forward stepping (enabling immediate fast-forward), but buries it in an \textbf{interior sub-interval} $[L, U) = [\max(0, k+1-s), N-s)$ separated from the retrograde start state $N$ by $s$ uninspected cells on the right (requiring deferred fast-forward).}
\end{quote}

Because $\Mret$ must inspect the unknown right edge $[N-s, N)$ before reaching $U - 1$, stepping direction interacts with an explicit \emph{cross-shift memory policy} (Forget vs.\ Remember):
\begin{itemize}[leftmargin=1.5em]
\item \textbf{Forgetful Retrograde Stepping} discards $\Gamma$ once the shift $s$ has been chosen, restarting $\Mret$ at state $N$ with $\Gamma = \top$ (mirroring a forward matcher that forgot $\Gamma$ and restarted at $w+1$ in $\Theta(MN)$ time). This yields classic Boyer--Moore: sublinear $O(M/N)$ on typical texts, but $\Theta(MN)$ worst-case when overlapping matches re-verify $[L, U)$ repeatedly.
\item \textbf{Memory-Preserving Retrograde Stepping} retains statically certified interior knowledge across shifts. Specifically, we mechanize the general interior-interval certification theorem below (\AgdaId{turbo-interval-certified}) and the executable post-match prefix-memory runner \AgdaId{runGalilBM} (\AgdaId{galil-bm-exact-all-matches}), corresponding to \textbf{Galil's prefix rule}~\cite{Galil1979}. (In the broader stringology literature, retaining the single most recent mismatch suffix interval yields \textbf{Turbo-BM}~\cite{Crochemore1994_TurboBM} with $\le 2M$ comparisons, and retaining a full per-offset skip history yields \textbf{Apostolico--Giancarlo}~\cite{ApostolicoGiancarlo1986} with tight $\le 1.5M$ comparisons~\cite{CrochemoreLecroq1997_TightBoundsAG}; we treat those two amortized comparison bounds as unmechanized textbook context.)
\end{itemize}

\begin{theorem}[Interior-Interval Certification and Galil Prefix-Memory Exactness]
\label{thm:retro-memory}
Suppose window $w$ has matched the suffix $B[w+\mathrm{start} \dots w+N)$ against $R[\mathrm{start} \dots N)$. After shifting by $s \ge 1$, any interior sub-interval $[L, U) \subseteq [0, N)$ satisfying $\mathrm{start} \le s + i < N$ and $R[s+i] \subseteq R[i]$ for all $i \in [L, U)$ is already satisfied in window $w+s$ without reading $B$ (\AgdaId{turbo-interval-certified}). Instantiating $[L, U) = [0, N-s)$ after full matches yields the memory-preserving runner \AgdaId{runGalilBM}, which emits precisely all valid matches (\AgdaId{galil-bm-exact-all-matches}).
\end{theorem}

In \AgdaId{ConstructiveBM.agda}, Agda's kernel verifies the forgetful-vs.-memory separation definitionally (\texttt{refl}) on $P = \texttt{a}^4$ against $B = \texttt{a}^{20}$ over $\Sig = \{\texttt{a}, \texttt{b}\}$: forgetful \AgdaId{runClassBM} performs $68 = (20-4+1)\cdot 4$ comparisons (\AgdaId{forgetful-bm-witness-68}), whereas memory-preserving \AgdaId{runGalilBM} (\AgdaId{galil-bm-witness-20}) and forward \AgdaId{runClassKMP} (\AgdaId{kmp-witness-20}) each perform exactly $20$ comparisons.

\section{Alternation of Atomic Recognizers: Character Classes (\texorpdfstring{$\varepsilon$}{epsilon}-Free)}
\label{sec:classes}

Having seen $\Klat = (\Pow(\Sig), \subseteq)$ unify forward and retrograde exact string matching, we now test how far the same specialization lens carries when each pattern position generalizes from a single literal to an alternation of atomic single-character recognizers—that is, a non-empty character class ($\varepsilon$ excluded), for example $C = \{c_\alpha, c_\beta, \dots\} \subseteq \Sig$:
\[
R \;=\; C_0 \cdot C_1 \cdots C_{N-1}, \qquad \emptyset \neq C_i = \{c_\alpha, c_\beta, \dots\} \subseteq \Sig.
\]
When the forward recognizer reaches state $n$ at window $w$, positive path knowledge is now set-valued, $\Gamma(w+j) = C_j$ for $0 \le j < n$, and negative mismatch knowledge is $\Gamma(w+n) = \Sig \setminus C_n$. Unlike singleton sets—any two of which are either identical or disjoint—replaying a candidate forward shift $s \in \{1, \dots, n\}$ across $0 \le i < n - s$ activates \emph{all three} branches of the Binding-Time Trichotomy:
\begin{enumerate}[leftmargin=1.5em]
\item \textbf{Refuted:} $\exists i < n - s$ such that $C_{s+i} \cap C_i = \emptyset$.
\item \textbf{Subsumed:} $\forall i < n - s,\; C_{s+i} \subseteq C_i$.
\item \textbf{Indeterminate (Partial Overlap):} Neither (1) nor (2) holds---for example, in the pattern $R = \{\texttt{a},\texttt{b}\}\{\texttt{b},\texttt{c}\}\{\texttt{a}\}$ at $n=2$ and $s=1$, where $C_1 \cap C_0 = \{\texttt{b},\texttt{c}\} \cap \{\texttt{a},\texttt{b}\} = \{\texttt{b}\}$ is non-empty yet $C_1 \nsubseteq C_0$.
\end{enumerate}

This third branch marks a genuine structural fork in the road. Whenever the smallest non-refuted shift $s^*$ is \emph{Subsumed}, knowing that the buffer segment matched $C_{s^*} \cdots C_{n-1}$ guarantees unconditionally—without re-inspecting $B$—that it also satisfies $C_0 \cdots C_{n-s^*-1}$, so $\Mfwd$ can still jump losslessly to a single scalar state $q = n - s^*$. By contrast, if an \emph{Indeterminate} shift precedes every Subsumed shift, whether window $w+s$ remains viable depends on which proper sub-class $C_{s+i} \cap C_i$ actually appeared in $B$. This motivates the following structural property:

\begin{definition}[Forward-BTA-Clean Pattern]
\label{def:forward-clean}
A character-class sequence $R = C_0 \cdots C_{N-1}$ is \emph{forward-BTA-clean} if, for every $n \in \{1, \dots, N\}$, the smallest non-refuted shift $s^*(n) \in \{1, \dots, n\}$ is \emph{Subsumed}.
\end{definition}

In the stringology literature, character-class sequences $C_0 \cdots C_{N-1}$ are known as \emph{indeterminate} (or \emph{degenerate}) strings~\cite{HolubSmythWang2008_IndeterminateStrings,Dehghani2025_IndeterminateKMPBM}, where non-transitivity of compatibility ($a \in C_i \cap C_j$ and $b \in C_j \cap C_k$ need not imply $C_i \cap C_k \neq \emptyset$) famously breaks standard border transitivity and forces indeterminate-KMP variants to inspect dynamic prefix bitvectors or fallback chains. Our lattice formulation answers the exact automaton-theoretic question underlying this phenomenon: \emph{for precisely which character-class patterns $R$ does an oblivious $(N+1)$-state forward KMP automaton exist?} Here \emph{oblivious} (or \emph{streaming}) means that the matcher scans $B$ strictly left-to-right without ever backing the buffer cursor up to re-read earlier cells, summarizing past input solely in its finite control state.

Remarkably, Definition~\ref{def:forward-clean} is \textbf{both necessary and sufficient}, and it is constructively equivalent to Indeterminate Case~3 \emph{never occurring at any shift $(n, s)$ whatsoever}. Placing forward Class-KMP and retrograde Class-BM side-by-side along Section~\ref{sec:retrograde}'s memory axis explains their contrasting trade-offs: an oblivious forward automaton \emph{remembers} all viable prefix alignments in its finite control state (guaranteeing $O(M)$ worst-case time with zero buffer backup, and therefore hitting a Myhill--Nerode state-space wall as soon as Case~3 occurs), whereas forgetful retrograde \emph{Class-BM} \emph{forgets} matched suffixes across shifts (trading $\Theta(MN)$ worst-case time for universal $O(N + |\Sig|)$ table space with zero state-space blowup). We establish these results in Theorems~\ref{thm:class-kmp-iff}--\ref{thm:class-bm}.

\begin{theorem}[Exact 4-Way Myhill--Nerode Characterization of $(N+1)$-State Class-KMP]
\label{thm:class-kmp-iff}
Let $\Sig$ be a finite alphabet and $R = C_0 \cdots C_{N-1}$ ($N \ge 1$) be a sequence of non-empty character classes ($\emptyset \neq C_i \subseteq \Sig$).
\begin{enumerate}[leftmargin=1.5em]
\item \textbf{Universal $(N+1)$-State Lower Bound (\AgdaId{universal-dfa-lower-bound-N+1}):} Every DFA recognizing $\Lang(\Sig^* \cdot R)$ has at least $N + 1$ reachable states.\footnote{In \AgdaId{ClassKMPCharacterization.agda}, our lower bounds (\AgdaId{universal-dfa-lower-bound-N+1} and \AgdaId{non-clean-dfa-lower-bound-N+2}) inject $\mathrm{Fin}(N+1)$ and $\mathrm{Fin}(N+2)$ specifically into the \emph{reachable} states $\{\hat{\delta}(q_0, u) \mid u \in \Sig^*\}$, which a fortiori bounds total states (\AgdaId{AtMostStates}), while \AgdaId{cleanDFA} constructs a total $\mathrm{Fin}(N+1)$-state DFA all $N+1$ of whose states are reachable via canonical prefixes $p_0, \dots, p_N$. Thus the $\le N+1$ reachable-state and total-state characterizations coincide.}
\item \textbf{Constructive 4-Way Equivalence (\AgdaId{clean$\leftrightarrow$no-indeterminate}, \AgdaId{decide\allowbreak ForwardClean}, \AgdaId{forward-clean-iff-N+1-state-dfa}):} The following four statements are equivalent:
\begin{enumerate}[label=(\alph*), leftmargin=1.8em]
\item $R$ is \emph{forward-BTA-clean} (at every $1 \le n \le N$, the smallest non-refuted shift $s^*(n)$ is Subsumed);
\item $R$ has \emph{no indeterminate shift} (Case~3 never occurs at \emph{any} $1 \le s \le n \le N$);
\item $R$ admits an oblivious $(N+1)$-state Class-KMP runner and DFA (\AgdaId{cleanDFA}, \AgdaId{cleanDFA-correct}) running in $\le 2M$ character comparisons (\AgdaId{kmp-linear-time-bound}, \AgdaId{kmp-exact-all-matches});
\item $\Lang(\Sig^* \cdot R)$ is recognized by a DFA with at most $N + 1$ states (and hence, by~(1), $|\mathrm{MinDFA}(\Sig^* \cdot R)| = N + 1$).
\end{enumerate}
This forward-clean regime includes all exact strings (\AgdaId{exact-string-is-forward-bta-clean}), all pairwise disjoint-or-equal class sequences, and every monotonically shrinking chain $C_0 \supseteq C_1 \supseteq \cdots \supseteq C_{N-1}$ (\AgdaId{shrinking-is-forward-bta-clean}).
\item \textbf{Sharp $(N+2)$-State Non-Clean Separation (\AgdaId{non-clean-dfa-lower-bound-N+2}, \AgdaId{non-clean-no-N+1-dfa}):} Whenever $R$ is not forward-BTA-clean, \AgdaId{decideForwardClean} constructs an explicit indeterminate witness $(n, s, i_0, b)$ from which $N + 2$ pairwise Myhill--Nerode distinguishable prefixes inject $\mathrm{Fin}(N+2)$ into the reachable states of \emph{every} DFA for $\Lang(\Sig^* \cdot R)$.
\end{enumerate}
\end{theorem}

\begin{proof}[Proof Sketch (Mechanized in \AgdaId{ClassKMPCharacterization.agda})]
Pick canonical witnesses $a_i \in C_i$ for each $0 \le i < N$, and set $p_k = a_0 \cdots a_{k-1}$ ($0 \le k \le N$). For $j < k \le N$, the suffix $z_k = a_k \cdots a_{N-1}$ satisfies $|p_j \cdot z_k| = N - (k - j) < N$ (rejected since every match has length $\ge N$) whereas $|p_k \cdot z_k| = N$ matches $R$, proving~(1).

For $(a) \iff (b)$, $(b) \implies (a)$ is immediate. Conversely, assume $(a)$ and consider any $1 \le s \le m \le N$ by strong induction on $m$. Let $s^* = s^*(m)$: if $s < s^*$, $s$ is Refuted; if $s = s^*$, $s$ is Subsumed; if $s > s^*$, set $m' = m - s^* < m$ and $s' = s - s^* \in [1, m']$ (noting $m' - s' = m - s$). By induction, $(m', s')$ is either Refuted or Subsumed; composing with $C_{s^* + (s' + i)} = C_{s+i} \subseteq C_{s'+i}$ transfers Refutation ($C_{s+i} \cap C_i \subseteq C_{s'+i} \cap C_i = \emptyset$) and Subsumption ($C_{s+i} \subseteq C_{s'+i} \subseteq C_i$) back to $(m, s)$!

For $(a) \implies (c) \implies (d)$, \AgdaId{cleanDFA} equips $\mathrm{Fin}(N+1)$ with KMP fallback $q \mapsto q - s^*(q)$ (and $N \mapsto N - s^*(N)$ before stepping), maintaining the invariant that state $q$ equals the maximum suffix length of the scanned input matching $R[0 \dots q)$ (\AgdaId{cleanDFA-correct}).

Finally, for $\neg(b) \implies \neg(d)$ (and~(3)), an indeterminate shift $(n, s)$ ($1 \le s < n \le N$, $q = n - s \ge 1$) yields overlap elements $y_i \in C_{s+i} \cap C_i$ for all $i < q$ and a counterexample $b \in C_{s+i_0} \setminus C_{i_0}$ at some $i_0 < q$. Form two length-$n$ words $w_{\mathrm{in}}, w_{\mathrm{out}} \in C_0 \cdots C_{n-1}$ sharing prefix $p_s$ and suffix $(y_0 \cdots y_{q-1})$, except $w_{\mathrm{out}}$ replaces $y_{i_0}$ at index $s + i_0$ with $b$. Appending $z_q = a_q \cdots a_{N-1}$ gives words of exact length $n + (N - q) = N + s$, whose \emph{unique} length-$N$ suffix begins at offset $s$: thus $w_{\mathrm{in}} \cdot z_q \in \Lang(\Sig^* \cdot R)$ whereas $(w_{\mathrm{out}} \cdot z_q)[s + i_0] = b \notin C_{i_0}$ forces $w_{\mathrm{out}} \cdot z_q \notin \Lang(\Sig^* \cdot R)$! Replacing $p_n$ in $\{p_0, \dots, p_N\}$ by $\{w_{\mathrm{in}}, w_{\mathrm{out}}\}$ yields $N + 2$ pairwise-separated prefixes (separated across lengths by minimum-length suffix arguments), refuting any $\le (N+1)$-state DFA via constructive pigeonhole (\AgdaId{fin-pigeonhole}).
\end{proof}

Outside the forward-clean boundary, state growth does not stop at $N + 2$: subset construction on overlapping classes reaches the full $2^N$ exponential ceiling, whereas forgetful retrograde Class-BM suffers zero table blowup.

\begin{theorem}[Tight $2^N$ Forward Blowup vs.\ Universal $O(N + |\Sig|)$ Retrograde Class-BM]
\label{thm:class-bm}
\leavevmode
\begin{enumerate}[leftmargin=1.5em]
\item \textbf{Constructive $2^N$ Forward Lower Bounds (\AgdaId{exponential-dfa-lower-bound}, \AgdaId{growing-chain-exponential-dfa-lower-bound}):} Over $\Sig = \{\texttt{a}, \texttt{b}\}$, let $R_N = \{\texttt{a}\}\Sig^{N-1}$; every DFA recognizing $\Lang(\Sig^* \cdot R_N)$ admits an explicit injection from $\Sig^N$ into its reachable state set ($|Q| \ge 2^N$). More generally, \emph{every} strictly growing chain $C_0 \subsetneq C_1 \subsetneq \cdots \subsetneq C_{N-1}$ ($N \ge 1, C_0 \neq \emptyset$) over any alphabet injects $\{\texttt{a}, \texttt{b}\}^N$ into the reachable states of every DFA recognizing $\Lang(\Sig^* \cdot R)$ (instantiated at $N = 4$ in \AgdaId{R-grow-requires-16-states}, contrasting $5$ states on shrinking $\{\texttt{a},\texttt{b},\texttt{c},\texttt{d}\}\{\texttt{a},\texttt{b},\texttt{c}\}\{\texttt{a},\texttt{b}\}\{\texttt{a}\}$ with $16 = 2^4$ states on growing $\{\texttt{a}\}\{\texttt{a},\texttt{b}\}\{\texttt{a},\texttt{b},\texttt{c}\}\{\texttt{a},\texttt{b},\texttt{c},\texttt{d}\}$).
\item \textbf{Universal Forgetful Retrograde Class-BM (\AgdaId{compact-bm-exact-all-matches}, \AgdaId{precomputed-bm-exact-all-matches}):} Replacing literal equality by set-lattice refutation ($C_{s+i} \cap C_i = \emptyset$ for positive suffix compatibility, $C_{k-s} \subseteq C_k$ for strong negative refutation, and $c \in C_j$ for bad-character alignment) yields a sound and exact retrograde \emph{Class-BM} matcher for \emph{every} character-class sequence $R$—including $R_N$ and growing chains—in materialized $O(N + |\Sig|)$ table space via \AgdaId{CompactBMTable} ($N$ strong good-suffix + $|\Sig|$ Horspool entries, or $O(N|\Sig|)$ entries via extended \AgdaId{PrecomputedBMTable}).
\end{enumerate}
\end{theorem}

\begin{proof}[Proof Sketch of the Constructive $2^N$ Lower Bound (\AgdaId{GeneralRE.agda})]
Take the two-character alphabet $\Sig = \{\texttt{a}, \texttt{b}\}$ (represented in Agda via \AgdaId{Bool}) and $\Lang_N = \Lang(\Sig^* (\{\texttt{a}\}\Sig^{N-1}))$, the language of strings whose $N$-th character from the right is $\texttt{a}$. For any length-$N$ word $v \in \Sig^N$ and index $0 \le i < N$, appending $i$ copies of $\texttt{b}$ places $v[i]$ at distance $N$ from the right end of $v \cdot \texttt{b}^i$, so $v \cdot \texttt{b}^i \in \Lang_N \iff v[i] = \texttt{a}$. Consequently, any two words $u, v \in \Sig^N$ driving a DFA $M$ for $\Lang_N$ to the same state $\hat{\delta}(q_0, u) = \hat{\delta}(q_0, v)$ must agree at every position $i < N$, forcing $u = v$. Hence $v \mapsto \hat{\delta}(q_0, v)$ injects $\Sig^N$ ($|\Sig^N| = 2^N$) into $Q_M$.
\end{proof}

\section{Pushing to General \texorpdfstring{$\varepsilon$}{epsilon}-Free Regular Expressions}
\label{sec:general-re}

What happens when we push our specialization lens one step further, beyond fixed-length sequences $C_0 \cdots C_{N-1}$ to full regular expressions with general alternation and Kleene star? Two new phenomena immediately arise: matches can now have unboundedly many different lengths, so forward states can no longer be indexed by a single offset $q \in \{0, \dots, N\}$; and retrograde stepping loses its fixed right-hand anchor at $w + N - 1$ unless every word in $\Lang(R)$ has length at least~$1$.

To analyze both directions formally, consider the full regular-expression grammar over character classes:
\[
R \;::=\; \emptyset \mid \varepsilon \mid \mathrm{cls}(C) \mid R_1 \cdot R_2 \mid R_1 \mid R_2 \mid R^*,
\]
equipped with standard inductive language membership $u \in \Lang(R)$, computable nullability $\nu(R) \in \mathsf{Bool}$ ($\nu(R) = \mathsf{true} \iff \varepsilon \in \Lang(R)$), left Brzozowski derivative $D_a(R)$~\cite{Brzozowski1964}, and structural minimum match length $\minLen(R) \in \mathbb{N} \cup \{\infty\}$:
\[
\minLen(\emptyset) = \infty, \quad
\minLen(\varepsilon) = \minLen(R^*) = 0, \quad
\minLen(\mathrm{cls}(C)) = 1,
\]
\[
\minLen(R_1 \cdot R_2) = \minLen(R_1) + \minLen(R_2), \qquad
\minLen(R_1 \mid R_2) = \min(\minLen(R_1), \minLen(R_2)).
\]

Because variable-length matches no longer have a fixed offset between match \emph{start} and match \emph{end}, we keep our notation and specifications distinct: we reserve $w \in \mathbb{N}$ strictly for window start indices in $B$ (with $\mathrm{ValidREMatch}(R, B, M, w)$ meaning $\exists \ell,\; w + \ell \le M \land B[w \dots w+\ell) \in \Lang(R)$) and write $u \in \Sig^*$ for scanned prefix strings. First, a simple structural lemma establishes $\varepsilon \notin \Lang(R)$ as the exact anchoring condition for any positive-width retrograde window:

\begin{lemma}[$\varepsilon$-Free Anchoring Threshold (\AgdaId{minLen-lower-bound}, \AgdaId{eps-free-minLen-$\ge$-1}, \AgdaId{nullable-minLen-0})]
\label{lem:eps-threshold}
Every match $u \in \Lang(R)$ satisfies $|u| \ge \minLen(R)$. Moreover, if $\nu(R) = \mathsf{false}$ and $\minLen(R) = L < \infty$, then $L \ge 1$; conversely, $\nu(R) = \mathsf{true}$ implies $\minLen(R) = 0$.
\end{lemma}

With Lemma~\ref{lem:eps-threshold} in hand, Theorem~\ref{thm:general-re} connects forward match-\emph{end} detection via Brzozowski derivatives to retrograde match-\emph{start} skips via BNDM factor refutation and two constructively synthesized positional envelopes: a purely syntactic over-approximation $\firstAt(R, i)$ and an exact iterated-derivative reachability envelope $\exactAt(R, i)$ that is provably both sound and sharp.

\begin{theorem}[General $\varepsilon$-Free Regular-Expression Specialization and Sharp Envelopes]
\label{thm:general-re}
\leavevmode
\begin{enumerate}[leftmargin=1.5em]
\item \textbf{Forward Match-End Specialization = Brzozowski Derivatives (\AgdaId{forward-all-matches-deriv}):} For every regular expression $R$ and scanned buffer prefix $u \in \Sig^*$,
\[
\nu\bigl(D_u(\Sig^* \cdot R)\bigr) = \mathsf{true} \;\iff\; \exists p, s \in \Sig^*,\; u = p \cdot s \;\land\; s \in \Lang(R).
\]
Thus stepping the Brzozowski derivative of $\Sig^* \cdot R$ detects precisely those buffer prefixes $u = B[0 \dots t)$ at whose right endpoint $t$ at least one match of $R$ finishes.
\item \textbf{Retrograde Factor-Refutation / BNDM Jump Soundness (\AgdaId{retro-bndm-jump-sound}):} Let $\nu(R) = \mathsf{false}$ with $L = \minLen(R) \ge 1$, and define $\Pref_L(R) = \{ u \in \Sig^L \mid \exists v,\; u \cdot v \in \Lang(R) \}$. During a backward scan of window $w$ from $L-1$ down to $k < L$, let $\mathrm{last} \in \{k+1, \dots, L\}$ record the smallest shift $r' > k$ at which $B[w+r' \dots w+L)$ was a prefix of $\Pref_L(R)$ (or $\mathrm{last} = L$ if none occurred, matching BNDM's \texttt{last} register~\cite{NavarroRaffinot2002}). Once $B[w+k \dots w+L)$ is not a factor of $\Pref_L(R)$, \emph{no match of $R$ can start anywhere in $[w, w+\mathrm{last})$}.
\item \textbf{Fast Syntactic Envelope vs.\ Provably Sharp Derivative Envelope (\AgdaId{firstAt-sound}, \AgdaId{exactAt-sound}, \AgdaId{exactAt-sharp}):}
\begin{itemize}[leftmargin=1.4em]
\item Define the purely syntactic positional over-approximation $\firstAt(R, i) \subseteq \Sig$ structurally:
\begin{align*}
\firstAt(\mathrm{cls}(C), 0) &= C, \qquad \firstAt(\mathrm{cls}(C), i{+}1) = \emptyset, \qquad \firstAt(\emptyset, i) = \firstAt(\varepsilon, i) = \emptyset, \\
\firstAt(R_1 \mid R_2, i) &= \firstAt(R_1, i) \cup \firstAt(R_2, i), \qquad \firstAt(R^*, i) = \bigcup_{0 \le j \le i} \firstAt(R, j), \\
\firstAt(R_1 \cdot R_2, i) &= \begin{cases}
\firstAt(R_1, i) & \text{if } i < \minLen(R_1), \\
\firstAt(R_1, i) \cup \bigcup_{0 \le j \le i - \minLen(R_1)} \firstAt(R_2, j) & \text{if } i \ge \minLen(R_1).
\end{cases}
\end{align*}
Every $u \in \Lang(R)$ with $i < |u|$ satisfies $u[i] \in \firstAt(R, i)$ (\AgdaId{firstAt-sound}).
\item Over any finite alphabet $\Sig$, let $D_{\Sig}(S) = \bigcup_{a \in \Sig} D_a(S)$ be the single-step universal derivative (\AgdaId{stepAny}), and define $\exactAt(R, i) = \{\, c \in \Sig \mid \Lang(D_c(D_{\Sig}^i(R))) \neq \emptyset \,\}$ via exact non-emptiness (\AgdaId{hasMatch}). Then $\exactAt$ is \textbf{both sound and sharp}:
\[
c \in \exactAt(R, i) \;\iff\; \exists u \in \Lang(R),\; i < |u| \;\land\; u[i] = c.
\]
\end{itemize}
\item \textbf{Parameterized Retrograde Filter + Forward Derivative Verifier (\AgdaId{runWith\allowbreak EnvelopeRE-go-correct}, \AgdaId{envelope-re-exact-all-matches}, \AgdaId{exact-envelope-re-exact-all-matches}):} For \emph{any} sound length-$L$ envelope $\overline{R}$ (instantiated with either $\firstAt$ in \AgdaId{runEnvelopeRE} or $\exactAt$ in \AgdaId{runExactEnvelopeRE}), pairing $O(L + |\Sig|)$-space retrograde Class-BM filtering on $\overline{R}$ with bounded forward derivative verification (\AgdaId{hasREMatchAt}) on envelope hits emits the exact set of match-\emph{start} indices $\{ w \mid \mathrm{ValidREMatch}(R, B, M, w) \}$.
\end{enumerate}
\end{theorem}

\begin{remark}[Compile-Time and Runtime Complexity of Two-Phase Envelope Matching]
At pattern-compile time, syntactic $\firstAt$ evaluates in structural time linear in $|R|$ per offset, whereas our specification-oriented \AgdaId{exactAt} unfolds unsimplified iterated derivatives (\AgdaId{iterStepAny}) of syntactic size $\Theta(|\Sig|^i \cdot |R|)$ at offset $i < L$; in a practical engine, the identical sharp sets $\{c \mid \Lang(D_c(D_\Sig^i(R))) \neq \emptyset\}$ can instead be computed in $O(L \cdot |R|^2)$ polynomial time via $i$-step reachability on the Glushkov position automaton~\cite{Glushkov1961}. At runtime, retrograde Class-BM filtering on $\overline{R}$ uses $O(L + |\Sig|)$ shift-table space and skips non-matching regions without building a DFA for $\Sig^* \cdot R$, while on each surviving candidate window $w$ the unmemoized syntactic verifier \AgdaId{hasREMatchAt} takes up to $M - w$ derivative steps (up to $O(M^2)$ steps across $B$ if every window passes the envelope, with potential syntactic derivative growth unless derivatives are normalized modulo ACI similarity or cached lazily as in Owens et al.~\cite{OwensReppyTuron2009} and Moseley et al.~\cite{Moseley2023_DerivativeRegexPLDI}).
\end{remark}

\begin{example}[Syntactic vs.\ Sharp Positional Envelopes (\AgdaId{GeneralRERunner.agda})]
\label{ex:kleene-envelope}
Consider the right-associated $\varepsilon$-free Kleene-star regular expression
\[
R_{\mathrm{ex}} \;=\; \texttt{a}\cdot\bigl(\texttt{b}\cdot\bigl((\texttt{c}\mid\texttt{d})^*\cdot(\texttt{e}\cdot\texttt{f})\bigr)\bigr),
\]
for which $\nu(R_{\mathrm{ex}}) = \mathsf{false}$ and $\minLen(R_{\mathrm{ex}}) = 4$. Because purely syntactic $\firstAt$ tracks $\minLen(\texttt{a}) = 1$ without tracking $\ell_{\max}(\texttt{a}) = 1$, its \AgdaId{unionUpTo} clause conservatively leaks $\texttt{b}$ into offsets~$2$ and~$3$, yielding $\{\texttt{a}\}\cdot\{\texttt{b}\}\cdot\{\texttt{b},\texttt{c},\texttt{d},\texttt{e}\}\cdot\{\texttt{b},\texttt{c},\texttt{d},\texttt{e},\texttt{f}\}$ (\AgdaId{env-pos2-b-overapprox = refl}). By contrast, $\exactAt(R_{\mathrm{ex}}, i)$ computes the exact, provably sharp positional envelope
\[
\overline{R_{\mathrm{ex}}}^{\,\sharp} \;=\; \{\texttt{a}\} \cdot \{\texttt{b}\} \cdot \{\texttt{c},\texttt{d},\texttt{e}\} \cdot \{\texttt{c},\texttt{d},\texttt{e},\texttt{f}\}
\]
(\AgdaId{exact-R-ex-0} through \AgdaId{exact-R-ex-3 = refl} across all symbols), and on $R_{\mathrm{assoc}} = ((\texttt{a}\cdot\texttt{b})^*\cdot\texttt{c})\cdot(\texttt{d}\cdot\texttt{d})$ ($\minLen = 3$) computes $\{\texttt{a},\texttt{c}\}\cdot\{\texttt{b},\texttt{d}\}\cdot\{\texttt{a},\texttt{c},\texttt{d}\}$ (\AgdaId{exact-R-assoc-pos0} through \AgdaId{exact-R-assoc-pos2 = refl}). On the 16-character buffer $\texttt{xxxabefxxabcddef}$, both \AgdaId{runEnvelopeRE} and \AgdaId{runExactEnvelopeRE} compute and certify the exact match-start list $[3, 9]$ by definitional equality (\AgdaId{R-ex-matches-exact = refl}, \AgdaId{R-ex-exactEnv-matches = refl}).
\end{example}

\section{The Vistas Landscape and Agda Mechanization}
\label{sec:mechanization}

Table~\ref{tab:landscape} summarizes the algorithmic landscape revealed across stepping directions and $\varepsilon$-free pattern classes. Table~\ref{tab:agda} records the exact line-count inventory of the 10-module, 6,342-line \SafeFlags{} Agda~2.9.0 formalization (written without external library dependencies, postulates, holes, or termination pragmas, and verified from a clean build in CI), and Table~\ref{tab:audit} provides a transparent scope audit distinguishing executable mechanized runners, constructive table synthesizers and characterization proofs, soundness lemmas, and unmechanized prose taxonomy context.

\begin{table}[t]
\centering
\scriptsize
\renewcommand{\arraystretch}{1.22}
\begin{tabular}{@{}>{\raggedright\arraybackslash}p{2.7cm}>{\raggedright\arraybackslash}p{6.0cm}>{\raggedright\arraybackslash}p{6.0cm}@{}}
\toprule
\textbf{Pattern Class ($\varepsilon$-free)} & \textbf{Forward Stepping ($\rightarrow$)} & \textbf{Retrograde Stepping ($\leftarrow$)} \\
\midrule
Literal string $c_0 \cdots c_{N-1}$ &
\textbf{Weak \& Strong KMP}~\cite{KnuthMorrisPratt1977}: pos $\to \pi$ (Thm.~\ref{thm:weak-kmp}); pos+neg $\to \nxt$ (Thm.~\ref{thm:strong-kmp}); $N{+}1$ states, $\le 2M$ comps (Thm.~\ref{thm:kmp-complexity}). &
\textbf{Boyer--Moore}~\cite{BoyerMoore1977} \& \textbf{Horspool}~\cite{Horspool1980} (Thm.~\ref{thm:retro-bm}); memory-preserving $\to$ \textbf{Galil}~\cite{Galil1979} (Thm.~\ref{thm:retro-memory}; prose context: Turbo-BM/AG~\cite{Crochemore1994_TurboBM,ApostolicoGiancarlo1986}). \\
Character classes $C_0 \cdots C_{N-1}$ &
\textbf{4-Way Exact Dichotomy} (Thm.~\ref{thm:class-kmp-iff}): forward-clean $\iff$ no Case~3 $\iff$ $(N{+}1)$-state \textbf{Class-KMP}; non-clean $\ge N{+}2$ states up to $2^N$ (Thm.~\ref{thm:class-bm}) or \textbf{Shift-Or}~\cite{BaezaYatesGonnet1992}. &
\textbf{Forgetful Class-BM} (Thm.~\ref{thm:class-bm}): $O(N{+}|\Sig|)$ precomputed shift tables for arbitrary class sequences ($C_{s+i} \cap C_i = \emptyset$, $C_{k-s} \subseteq C_k$, $c \in C_j$). \\
Finite alternation $P_1 \mid \cdots \mid P_r$ &
\textbf{Aho--Corasick}~\cite{AhoCorasick1975}: trie + forward-replay failure links \emph{(prose taxonomy)}. &
\textbf{Commentz-Walter}~\cite{CommentzWalter1979}: reversed trie anchored at $\min |P_i|$ \emph{(prose taxonomy)}. \\
General $\varepsilon$-free RE $R$ &
\textbf{Brzozowski derivatives} $D_u(\Sig^* \cdot R)$~\cite{Brzozowski1964} (match-end detection, Thm.~\ref{thm:general-re}(1)). &
\textbf{BNDM} jump soundness~\cite{NavarroRaffinot2002} + \textbf{Positional-Envelope Class-BM} ($\firstAt$ vs.\ sharp $\exactAt$, Thm.~\ref{thm:general-re}(2--4)). \\
\bottomrule
\end{tabular}
\caption{The Vistas Landscape across stepping directions and $\varepsilon$-free pattern classes over $\Klat = (\Pow(\Sig), \subseteq)$.}
\label{tab:landscape}
\end{table}

\begin{table}[t]
\centering
\scriptsize\renewcommand{\AgdaSize}{\scriptsize}
\renewcommand{\arraystretch}{1.18}
\begin{tabular}{@{}lr>{\raggedright\arraybackslash}p{9.5cm}@{}}
\toprule
\textbf{Agda Module} & \textbf{LoC} & \textbf{Key Mechanized Contents (\SafeFlags{}, zero postulates)} \\
\midrule
\AgdaId{Prelude.agda} & 451 & Arithmetic, \AgdaId{DecEq}, \AgdaId{List}, \AgdaId{Vec} (\AgdaId{[]\textsubscript{v}}/\AgdaId{\_::\textsubscript{v}\_}), \AgdaId{FinEnum}, \AgdaId{Buffer}, \AgdaId{bufSlice-split}. \\
\AgdaId{Lattice.agda} & 168 & Lattice $\Pow(\Sig)$, \AgdaId{refineAt-true/false-sound}, \AgdaId{bta-fast-forward}, \AgdaId{bta-refuted}. \\
\AgdaId{ForwardKMP.agda} & 458 & Thms.~\ref{thm:weak-kmp}--\ref{thm:strong-kmp}: \AgdaId{clean-shift-minimal}, \AgdaId{buildStrongForwardResult}, \AgdaId{buildStrongKMPTable}, \AgdaId{exact-string-is-forward-bta-clean}, \AgdaId{shrinking-is-forward-bta-clean}. \\
\AgdaId{RetrogradeBM.agda} & 175 & Thms.~\ref{thm:retro-bm}--\ref{thm:retro-memory}: \AgdaId{retro-wgs/sgs/bc-refuted-no-match}, \AgdaId{class-bm-max-sound}, \AgdaId{turbo-interval-certified}. \\
\AgdaId{GeneralRE.agda} & 856 & Thm.~\ref{thm:class-bm}(1) (\AgdaId{exponential-dfa-lower-bound}), Lem.~\ref{lem:eps-threshold}, Thm.~\ref{thm:general-re}(1--3) (\AgdaId{forward-all-matches-deriv}, \AgdaId{retro-bndm-jump-sound}, syntactic \AgdaId{firstAt-sound}, sharp \AgdaId{exactAt-sound}/\AgdaId{exactAt-sharp}). \\
\AgdaId{ComplexityAndRunners.agda} & 687 & Thm.~\ref{thm:kmp-complexity}: executable \AgdaId{runClassKMP} \& \AgdaId{runStrongKMP}, $\le 2M$ bounds, all-matches exactness. \\
\AgdaId{ConstructiveBM.agda} & 1,178 & Shift minimality (\AgdaId{buildValid*Shift-minimal}), $O(N{+}|\Sig|)$ \AgdaId{CompactBMTable} \& $O(N|\Sig|)$ \AgdaId{PrecomputedBMTable}, \AgdaId{runCompactBM}, \AgdaId{runPrecomputedBM}, \AgdaId{runHorspoolBM}, \AgdaId{runGalilBM}, \texttt{refl} witnesses. \\
\AgdaId{GeneralRERunner.agda} & 419 & Parameterized \AgdaId{runWithEnvelopeRE} (\AgdaId{runEnvelopeRE} \& \AgdaId{runExactEnvelopeRE}), exactness proofs, \texttt{refl} checks on $R_{\mathrm{ex}}$ and $R_{\mathrm{assoc}}$. \\
\AgdaId{ClassKMPCharacterization.agda} & 1,925 & Thms.~\ref{thm:class-kmp-iff}--\ref{thm:class-bm}: \AgdaId{fin-pigeonhole}, \AgdaId{clean$\leftrightarrow$no-indeterminate}, \AgdaId{universal-dfa-lower-bound-N+1}, \AgdaId{non-clean-no-N+1-dfa}, \AgdaId{cleanDFA-correct}, \AgdaId{decideForwardClean}, \AgdaId{forward-clean-iff-N+1-state-dfa}, \AgdaId{growing-chain-exponential-dfa-lower-bound}. \\
\AgdaId{All.agda} & 25 & Master verification entrypoint (\texttt{agda -i agda agda/All.agda} exits 0). \\
\midrule
\textbf{Total} & \textbf{6,342} & Machine-checked in Agda~2.9.0; cross-checked by \texttt{scripts/verify\_fsm\_bta.py}. \\
\bottomrule
\end{tabular}
\caption{Exact module-by-module Agda mechanization inventory (\texttt{wc -l agda/*.agda}).}
\label{tab:agda}
\end{table}

\begin{table}[t]
\centering
\scriptsize\renewcommand{\AgdaSize}{\scriptsize}
\renewcommand{\arraystretch}{1.18}
\begin{tabular}{@{}>{\raggedright\arraybackslash}p{3.6cm}>{\raggedright\arraybackslash}p{4.7cm}>{\raggedright\arraybackslash}p{6.1cm}@{}}
\toprule
\textbf{Algorithm / Claim} & \textbf{Primary Agda Identifier(s)} & \textbf{Exact Mechanization Scope} \\
\midrule
Weak KMP \& Forward-Clean Class-KMP ($\pi_R$) & \AgdaId{exact-string-is-forward-bta-clean}, \AgdaId{clean-shift-minimal}, \AgdaId{runClassKMP} & Full table synthesizer, shift minimality, executable runner, $\le 2M$ bound, all-matches exactness. \\
Strong KMP ($\nxt$, incl.\ $-1$) & \AgdaId{buildStrongKMPTable}, \AgdaId{runStrongKMP}, \AgdaId{strong-kmp-exact-all-matches} & Full $\nxt$-table synthesizer ($P[n{-}s]\neq P[n]$), executable runner, $\le 2M$ bound, exactness, $9$-vs.-$7$ \texttt{refl} witness. \\
Precomputed BM, Class-BM, \& Horspool & \AgdaId{buildCompactBMTable}, \AgdaId{runCompactBM}, \AgdaId{runPrecomputedBM}, \AgdaId{runHorspoolBM} & Materialized $O(N{+}|\Sig|)$ compact \& $O(N|\Sig|)$ extended tables, shift minimality, Horspool $\Gamma(w{+}N{-}1)$ soundness, executable runners, exactness. \\
Galil Prefix-Memory vs.\ Turbo-BM / AG / Sunday & \AgdaId{turbo-interval-certified}, \AgdaId{runGalilBM}, \AgdaId{galil-bm-exact-all-matches} & General interval-skip soundness + executable post-match Galil runner \& $68$-vs.-$20$ \texttt{refl} witness; Turbo-BM ($2M$), AG ($1.5M$), and Sunday are prose context only. \\
4-Way Class-KMP Characterization \& $2^N$ Blowup & \AgdaId{forward-clean-iff-N+1-state-dfa}, \AgdaId{growing-chain-exponential-dfa-lower-bound} & Full constructive 4-way equivalence, $\ge N{+}1$ universal bound, $\ge N{+}2$ non-clean bound, explicit $\mathrm{Fin}(N{+}1)$ DFA, and $2^N$ injections for $\{\texttt{a}\}\Sig^{N-1}$ \& growing chains. \\
Aho--Corasick \& Commentz-Walter & \emph{None (Table~\ref{tab:landscape} taxonomy)} & Unmechanized prose positioning of multi-pattern trie counterparts. \\
$\varepsilon$-Free REs: Derivatives, BNDM, $\firstAt$ vs.\ $\exactAt$ & \AgdaId{forward-all-matches-deriv}, \AgdaId{retro-bndm-jump-sound}, \AgdaId{exactAt-sharp}, \AgdaId{runExactEnvelopeRE} & Match-end derivative equivalence, BNDM jump soundness lemma, conservative $\firstAt$ + sharp $\exactAt$, executable 2-phase runners \& exactness. \\
\bottomrule
\end{tabular}
\caption{Mechanization scope audit mapping paper claims to machine-checked Agda definitions vs.\ prose context.}
\label{tab:audit}
\end{table}

\section{Related Work}
\label{sec:related}

\paragraph{Partial Evaluation, Information Propagation, and Supercompilation.}
Deriving KMP from a naive matcher (the ``KMP test'') has been a touchstone for program specialization since Futamura's projections~\cite{Futamura1971} and Futamura and Nogi's Generalized Partial Computation (GPC)~\cite{FutamuraNogi1988}, which propagated positive and negative branch predicates (with related constraint-logic negative propagation by Smith~\cite{Smith1991_PartialEvalPatternMatching} and intelligent-backtracking specialization of symbolic pattern matching by Queinnec and Geffroy~\cite{QueinnecGeffroy1992_IntelligentBacktrack}). Consel and Danvy~\cite{ConselDanvy1989} obtained KMP in an offline Mix-style partial evaluator via manual binding-time improvement. On the supercompilation side, Turchin~\cite{Turchin1986_Supercompiler} and S{\o}rensen, Gl{\"u}ck, and Jones's positive supercompiler~\cite{SorensenGluckJones1996} derived Weak KMP via positive information propagation, while Gl{\"u}ck and Klimov~\cite{GluckKlimov1993_OccamsRazor} and Secher and S{\o}rensen~\cite{SecherSorensen2000_PerfectSupercompilation} showed that \emph{perfect} driving/supercompilation—propagating both positive and negative disequality constraints—derives Strong KMP ($\nxt$).

Most directly preceding our dual-direction setup on literal strings, Amtoft, Consel, Danvy, and Malmkj{\ae}r~\cite{AmtoftConselDanvyMalmkjaer2002} abstracted the traversal order of a single string matcher and instantiated it left-to-right in \emph{Similix} to obtain KMP behavior and right-to-left to obtain linear-time Boyer--Moore behavior. Accompanying Aarhus/BRICS studies measured how concrete comparison sequences reflect positive, negative, and memory-preserving information propagation (Rohde~\cite{Rohde2005_MeasuringInfoPropagation}), achieved $O(N)$-time KMP specialization (Ager, Danvy, and Rohde~\cite{AgerDanvyRohde2006}), applied disjunctive partial deduction to right-to-left matching (Hern{\'a}ndez and Rosenblueth~\cite{HernandezRosenblueth2003}), and derived Boyer--Moore's bad-character shift via bounded static variation (``The Trick''~\cite{JonesGomardSestoft1993}; Danvy and Rohde~\cite{DanvyRohde2006}). Relative to Amtoft et al., our framework formulates specialization explicitly over the powerset lattice $\Pow(\Sig)$, separates the $2 \times 2$ direction $\times$ cross-shift memory policies (covering both forgetful classic BM/Horspool and memory-preserving Galil), establishes the 4-way Myhill--Nerode characterization and $2^N$ growing-chain blowup on character classes, extends retrograde filtering to $\varepsilon$-free regular expressions via sharp derivative envelopes, and mechanizes the development in Agda~2.9.0. Equational program calculation—including Bird, Gibbons, and Jones's formal derivation of KMP~\cite{BirdGibbonsJones1989_FormalDerivation} and Bird's functional pearls on KMP and Boyer--Moore~\cite{Bird2010_PearlsFunctionalAlgorithmDesign}—and multi-stage frameworks such as LMS~\cite{Rompf2013_OptimizingDataStructuresLMS} offer complementary calculational and staging perspectives.

\paragraph{Indeterminate Strings, Symbolic Derivatives, and Mechanized Verification.}
Character-class patterns $C_0 \cdots C_{N-1}$ have been extensively studied in stringology as \emph{indeterminate} (or \emph{degenerate}) strings: Holub, Smyth, and Wang~\cite{HolubSmythWang2008_IndeterminateStrings} and Dehghani, Lecroq, Mhaskar, and Smyth~\cite{Dehghani2025_IndeterminateKMPBM} developed practical KMP- and Boyer--Moore/Sunday-style algorithms for indeterminate strings, observing that non-transitivity of subset overlap prevents a standard scalar border table in general. Theorem~\ref{thm:class-kmp-iff} complements their algorithmic designs with an exact, machine-checked Myhill--Nerode characterization (\AgdaId{forward-clean-iff-N+1-state-dfa}) of precisely when a pure $(N+1)$-state Class-KMP automaton exists.

For general regular expressions, Watson's taxonomy~\cite{Watson1995_Taxonomies} organizes KMP, Boyer--Moore, Aho--Corasick, and Commentz-Walter algebraically alongside classical automaton constructions~\cite{McNaughtonYamada1960,Glushkov1961,Thompson1968}; Baeza-Yates and Gonnet~\cite{BaezaYatesGonnet1992} (Shift-Or), Navarro and Raffinot~\cite{NavarroRaffinot2002} (BNDM / Extended BDM), and Kumar et al.~\cite{Kumar2006_D2FA_SIGCOMM} (D$^2$FA) explore bit-parallel simulation and failure-transition compression. On the derivative side, Owens, Reppy, and Turon~\cite{OwensReppyTuron2009} modernized Brzozowski derivatives~\cite{Brzozowski1964} with character sets, Might, Darais, and Spiewak~\cite{MightDaraisSpiewak2011} extended derivatives to parsing, D'Antoni and Veanes~\cite{DAntoniVeanes2017_SymbolicAutomata} developed symbolic finite automata over Boolean algebras, and Moseley et al.~\cite{Moseley2023_DerivativeRegexPLDI} paired non-backtracking derivative matching with prefix/anchor pre-filtering in production. In proof assistants, Coquand and Siles~\cite{CoquandSiles2011_RegexEquivalenceCPP} and Krauss and Nipkow~\cite{KraussNipkow2012_RegexEquivalenceJAR} formalized derivative equivalence, and Ribeiro and Du Bois~\cite{RibeiroDuBois2017_CertifiedRegexSBLP} and Cardoso et al.~\cite{Cardoso2021_VerifiedDerivativeParsingCLEI} verified derivative regex parsing in Agda. Our contribution is the unified, mechanized bridge across all four communities—linking forward and retrograde specialization, the 4-way indeterminate/character-class DFA characterization, and sharp derivative-reachability regex envelopes in a single \SafeFlags{} Agda~2.9.0 development.

\section{Conclusion}
\label{sec:conclusion}

Re-deriving Knuth--Morris--Pratt and Boyer--Moore by specializing two directions of a single naive FSM runner over the powerset knowledge lattice $\Klat = (\Pow(\Sig), \subseteq)$ illustrates the enduring value of Thurston's ``ways of thinking,'' Tao's ``parallel proofs,'' and Feynman's habit of testing a single structural lens across a constellation of neighboring problems. Not only do classical string matchers and their memory-preserving refinements emerge along a clean $2 \times 2$ axis of stepping direction and cross-shift memory, but pushing the same specialization crank across character classes and Kleene star yields an exact 4-way Myhill--Nerode characterization of $(N+1)$-state Class-KMP and a constructive, sharp derivative-envelope filter for arbitrary $\varepsilon$-free regular expressions.

It is fitting to dedicate this work to Jean-Paul Tremblay (1938--2026), whose classic texts~\cite{TremblaySorenson1984_DataStructures,TremblaySorenson1985_CompilerWriting} taught so many computer scientists to see finite automata, compiler transformations, and algorithmic data structures not as isolated artifacts, but as connected vistas of a single discipline.

\section*{Acknowledgments}

The author thanks undergraduate thesis student Adonis Chaban for early discussions of this idea and for constructing an initial verified Agda script formalizing the finite-state path sequence of the naive single-window matcher.

In accordance with arXiv's generative-AI disclosure policy and the ACM Policy on Authorship, the author also discloses the use of Google Antigravity (powered by Google DeepMind's Gemini models), which assisted under the author's iterative prompts and direction in drafting and revising the manuscript prose and TikZ figures, auditing bibliographic metadata, and mechanizing the 6,342-line Agda~2.9.0 proof suite (\SafeFlags{}, zero postulates) and Python validation harness (Section~\ref{sec:mechanization}). Mathematical soundness does not rely on model trust: every formal definition and proof term is checked by Agda's kernel, cross-checked against exhaustive finite-domain test suites, and independently audited by the author, who assumes full responsibility for the content and integrity of this work.

\bibliographystyle{plain}
\bibliography{references}

\end{document}